\documentclass[11pt,a4paper]{amsart}
\usepackage[T1]{fontenc}
\usepackage{lmodern,amsmath,amssymb,amsthm,mathrsfs}
\usepackage[expansion=false]{microtype}
\usepackage[a4paper,hmargin=23mm,top=23mm,bottom=24mm]{geometry}
\usepackage{booktabs,enumitem}
\usepackage[hidelinks,breaklinks=true]{hyperref}

\newcommand{\R}{\mathbb R}
\newcommand{\C}{\mathbb C}
\newcommand{\Y}{\mathcal Y}
\newcommand{\Sph}{\mathbb S^1}
\newcommand{\RP}{\mathbb{RP}^1}
\newcommand{\Lh}{L_h}
\DeclareMathOperator{\Dom}{dom}
\DeclareMathOperator{\supp}{supp}
\DeclareMathOperator{\diag}{diag}
\DeclareMathOperator{\rank}{rank}
\DeclareMathOperator{\ran}{ran}
\DeclareMathOperator{\dist}{dist}
\DeclareMathOperator{\Span}{span}
\newtheorem{theorem}{Theorem}[section]
\newtheorem{lemma}[theorem]{Lemma}
\newtheorem{corollary}[theorem]{Corollary}
\theoremstyle{remark}
\newtheorem{remark}[theorem]{Remark}
\numberwithin{equation}{section}
\setlist[enumerate]{label=\textup{(\roman*)},leftmargin=25pt,itemsep=3pt,topsep=4pt}
\allowdisplaybreaks[2]
\title[Sharp limits for biharmonic point interactions]{Sharp resolution limits for three coalescing biharmonic point interactions}
\author[N. Tokmagambetov]{Niyaz Tokmagambetov}
\address{Institute of Mathematics and Mathematical Modeling, Almaty, Kazakhstan}
\email{niyaz.tokmagambetov@gmail.com}
\date{26 November 2026}
\subjclass[2020]{Primary 35R30, 47A55. Secondary 35J40, 47B25, 94A12}
\keywords{Biharmonic operator, point interaction, singular limit, inverse problem,
  finite measurements, resolution limit}

\begin{document}

\begin{abstract}
We recover three equally spaced point interactions of opposite signs
for the planar biharmonic operator from finitely many measurements on
a circular arc. The response has rank three and its limit has rank two.
We prove uniform Lipschitz stability up to coalescence for the centre,
axis, both couplings and a logarithmic spacing parameter. We determine
the sharp noise threshold for detecting rank three and the minimax
relative error in the spacing. The error bounds hold for smooth
potentials if the approximation error is at most half the noise bound.
\end{abstract}
\maketitle

\section{Introduction}

The unknowns are the spacing $h\in(0,1)$ and $p=(z,[e],\beta,\vartheta)$,
where $z\in\R^2$, $e\in\Sph$, $[e]=\{e,-e\}$ and $\beta,\vartheta\in\R$.
Let $H_h$ be the operator associated with the form
\begin{equation}\label{intro:form}
 q_h[u]=\|\Delta u\|_2^2+
 \frac{|u(z-he)|^2+|u(z+he)|^2}{b_o(h)}
 +\frac{|u(z)|^2}{b_c(h)},\qquad u\in H^2(\R^2),
\end{equation}
where $b_o,b_c$ are given by \eqref{fw:eq-strengths}.
By \cite{Tokmagambetov2026Scalar}, for some $\Lambda>0$ and all small $h$,
\[
 b_o(h)>0>b_c(h),\qquad H_h\ge-\Lambda,\qquad
 (H_h+\lambda)^{-1}\longrightarrow R_*(\lambda)=(H_*+\lambda)^{-1}
\]
in operator norm as $h\downarrow0$ for each $\lambda>\Lambda$.
Fix such a $\lambda$. For the free resolvent $R_0(\lambda)=(\Delta^2+\lambda)^{-1}$
with Green function $G_\lambda$ we have
\[
 \ran(R_*(\lambda)-R_0(\lambda))
 =\Span\{G_\lambda(\cdot-z),\partial_e^2G_\lambda(\cdot-z)\}.
\]

Let $\gamma$ be a nonempty open arc of a circle $\Gamma$ enclosing
the sites. The compact parameter set $\mathcal P$ of
Section~\ref{sec:joint} satisfies $\inf_{p\in\mathcal P}\dist(z,\Gamma)>0$.
Applying $\mathcal Tu=(u,\partial_\nu u)|_\gamma$ in both kernel
variables gives the near-field response and its limit
\[
 F_h(p)=\mathcal T\bigl((H_h+\lambda)^{-1}-R_0(\lambda)\bigr)\mathcal T^*,
 \qquad
 F_0(p)=\mathcal T\bigl(R_*(\lambda)-R_0(\lambda)\bigr)\mathcal T^* .
\]

\subsection{Main results}

Set
\begin{equation}\label{intro:scale}
 \Lh=\log(1/h),\qquad s=\Lh^{-1},\qquad
 \mathscr F(p,s)=
 \begin{cases}
 F_{\exp(-1/s)}(p),&s>0,\\
 F_0(p),&s=0 .
 \end{cases}
\end{equation}
By Theorem~\ref{thm:joint-recovery}, there is a finite-rank orthogonal
projection $P_m$ such that $F_m=P_m\mathscr F P_m$ satisfies
\[
 \|F_m(p,s)-F_m(p',t)\|\asymp
 \|\mathscr F(p,s)-\mathscr F(p',t)\|\asymp d_{\mathcal P}(p,p')+|s-t|
\]
for $p,p'\in\mathcal P$ and $0\le s,t\le s_0$, where $s_0>0$.

The even part contributes $F_0(p)+O(h^2\Lh)$ and the odd part
determines the coefficient of $s$. For $d=-\mathcal T\partial_eG_\lambda(\cdot-z)$,
\begin{equation}\label{intro:transverse}
 \begin{aligned}
 \mathscr F(p,s)&=F_0(p)-\tfrac{8\pi}3s\,dd^*+\mathcal R(p,s),\\
 \|\mathcal R\|+\|D_p\mathcal R\|+s\|\partial_s\mathcal R\|&\le Cs^2 .
 \end{aligned}
\end{equation}
Let $Q$ project orthogonally onto $(\ran F_0(p))^\perp$. For every tangent vector $v$,
\[
 Q(D_pF_0(p)v)Q=0,\qquad
 Q\partial_s\mathscr F(p,0)Q=-\tfrac{8\pi}3(Qd)(Qd)^*\ne0 .
\]
Hence $\partial_s\mathscr F(p,0)\notin\ran D_pF_0(p)$.

For fixed $t\ne0$,
\[
 \|F_h(p)-F_0(p)\|\asymp\Lh^{-1},\quad
 \|F_{e^th}(p)-F_h(p)\|\asymp
 \left|\frac1{\Lh-t}-\frac1{\Lh}\right|
 =\frac{|t|}{\Lh(\Lh-t)}\asymp\Lh^{-2}.
\]
Assume $\|Y-F_m(p,s)\|\le\eta$. To estimate the relative error in $h$,
fix $a>0$, restrict $h$ to $|\log(h/h_*)|\le a$ and put $L_*=\log(1/h_*)$.
With $c$ as in \eqref{eq:joint-bilip}, Theorems~\ref{thm:resolution-upper}--\ref{thm:resolution-detection}
give the following estimates.
\begin{center}
\begin{tabular}{@{}ll@{}}
\toprule
Quantity & Estimate \\
\midrule
Error of a residual minimizer
 & $d_{\mathcal P}(\widehat p,p)+|\widehat s-s|\le 2\eta/c$ \\
Minimax relative error in $h$
 & $\mathfrak R_{\rm pt}(\eta;h_*)\asymp\min\{1,\eta L_*^2\}$ \\
Noise threshold for detecting rank three
 & $\asymp\sigma_3(F_m(p,s))\asymp\Lh^{-1}$ \\
\bottomrule
\end{tabular}
\end{center}
The lower bound for $\mathfrak R_{\rm pt}$ holds even with full data and known $p$.
Thus $\mathfrak R_{\rm pt}\to0\iff\eta L_*^2\to0$.

Replace $\delta_{x_j}$ by $\rho_\varepsilon(\cdot-x_j)$ as in
\eqref{sm:eq-potential} with $\varepsilon=h^q$, $q>2$, and $\rho$ a
smooth probability density. For $\lambda=\Lambda+1$, Theorem~\ref{sm:thm-smooth} and
Corollary~\ref{sm:cor-response} give $\widetilde H_{h,\varepsilon}\ge-\Lambda$ and
\[
 \max\bigl\{\|(\widetilde H_{h,\varepsilon}+\lambda)^{-1}-(H_h+\lambda)^{-1}\|,
             \|\widetilde F_{h,\varepsilon}-F_h\|\bigr\}
 \le E(p,h):=C\bigl(h^q\sqrt{\Lh}+h^{2q-4}(1+q\Lh)\bigr).
\]
Put $E_*=\sup\{E(p,h):p\in\mathcal P,\ |\log(h/h_*)|\le a\}$. Then
\[
 \|Y-P_m\widetilde F_{h,\varepsilon}(p)P_m\|\le\eta
 \quad\Longrightarrow\quad
 \|Y-F_m(p,s)\|\le\eta+E(p,h)\le\eta+E_* .
\]
Thus the upper bounds hold with $\eta+E_*$ in place of $\eta$.
For $\eta\ge2E_*$ we have $\eta\pm E_*\asymp\eta$.
The proof of Corollary~\ref{cor:resolution-smooth} gives
\[
 \mathfrak R_{\rm pt}(\eta-E_*;h_*)\le\mathfrak R_{\rm sm}(\eta;h_*)
 \le\mathfrak R_{\rm pt}(\eta+E_*;h_*).
\]
Thus $\mathfrak R_{\rm sm}(\eta;h_*)\asymp\mathfrak R_{\rm pt}(\eta;h_*)
\asymp\min\{1,\eta L_*^2\}$.

\subsection{Earlier work}

For the general theory of point interactions and the corresponding
resolvent formulas see
\cite{Albeverio2000Singular,Albeverio2005Solvable,Posilicano2008Extensions}.
Karpeshina and Pavlov \cite{Karpeshina1986Zero} classified point
interactions for $\Delta^2$ in $\R^2$. Fraguela Collar
\cite{FraguelaCollar1981Perturbation,FraguelaCollar1987Perturbation}
considered $\delta$-potentials for polyharmonic operators.

In the Cheon--Shigehara model \cite{Cheon1998Realizing}, three
$\delta$-interactions on $\R$ approach one point. Exner, Neidhardt
and Zagrebnov \cite{Exner2001Approximations} proved norm resolvent
convergence for this model. For resonant, two-scale and fourth-order
approximations see \cite{Golovaty2013Norm,Golovaty2013TwoScale,Manko2010Spectral}.
Eigenvalues may tend to $-\infty$ even if the resolvents converge
in norm \cite{Golovaty2025Negative}. For \eqref{intro:form} we prove
that, for some $h_0>0$,
\[
 \inf_{0<h<h_0}\inf\sigma(H_h)
 =\inf_{\substack{0<h<h_0,\ u\in H^2(\R^2)\\ \|u\|_2=1}}q_h[u]
 \ge-\Lambda .
\]

Logarithmic terms also occur in plate problems with small clamped
regions or point constraints
\cite{Campbell2001Asymptotics,Kropinski2011Asymptotic,Lindsay2015Transition}.
Borisov and Exner \cite{Borisov2023Approximation} estimated the error
in approximating second-order point interactions by geometric
perturbations. The limit in \cite{Tokmagambetov2026Scalar} satisfies
$\partial_e^2G_\lambda(\cdot-z)\in\ran(R_*(\lambda)-R_0(\lambda))$.
Here we estimate the first correction and its derivatives.
The bounds in \eqref{fw:eq-leading} and \eqref{intro:transverse}
are uniform for $(\beta,\vartheta)$ in compact sets.

Gesztesy and Ramm \cite{Gesztesy2000Inhomogeneities} used Green
functions to recover point inhomogeneities. We recover the centre
and the axis by a range test as in MUSIC and the factorization method
\cite{Kirsch2002Music}. Since $\ker Q=\ran F_0(p)$,
Lemma~\ref{lem:joint-jets} gives
\[
 Q\mathcal T\partial_{e'}^2G_\lambda(\cdot-z')=0
 \quad\Longleftrightarrow\quad z'=z\ \text{and}\ e'=\pm e
 \qquad(z'\ \text{inside }\Gamma,\ e'\in\Sph).
\]
For Lipschitz stability on compact sets and reconstruction from finitely
many measurements see
\cite{Alberti2022Finite,Alberti2022Independent,Alberti2023Manifolds,Bourgeois2013Lipschitz,Harrach2019Uniqueness}.

Donoho \cite{Donoho1992Superresolution} studied how sparsity affects
resolution. Cand\`es and Fernandez-Granda \cite{Candes2014Theory}
used convex optimization to recover separated sources.
For closely spaced sources, bounds on the errors in recovering
positions and amplitudes from Fourier data are given in
\cite{Batenkov2021Superresolution,Liu2023Positive}.
For point masses and their derivatives see \cite{Batenkov2023Generalized}.
Liu and Zhang \cite{Liu2021Resolution} compared the noise levels
at which one can count and locate sources. Liu and Ammari
\cite{Liu2024Twopoint} studied two-point resolution. For the nonlinear
Foldy--Lax model see \cite{Alberti2024Localization}.

For two positive biharmonic defects at distance $h$, the stability
factors for positions and strengths are $h^{-2}$ and $h^{-3}$,
respectively \cite{Tokmagambetov2026Optimal}. For the triplet in
\eqref{intro:form}, \eqref{fw:eq-signs} and \eqref{intro:scale} give
\[
 h^2\Lh\,(b_o^{-1},b_c^{-1})=(4\pi,-8\pi)+O(\Lh^{-1}),
 \qquad h=e^{-1/s},\qquad \frac{d\log h}{ds}=s^{-2}=\Lh^2 .
\]
For inverse problems involving radiating biharmonic waves see
\cite{CejaAyala2026Factorization,Chang2024Analysis,Li2025Nonradiating,Liu2026Identifying}.

\subsection{Notation}

We use real spaces for the data and complex $L^2$ for the resolvents.
Inner products are linear in the second variable. We denote the
operator norm by $\|\cdot\|$ and write $X\asymp Y$ if $cY\le X\le CY$.
The constants $c,C>0$ depend only on the parameter set, the arc and
the shift. Put $c_0=1/(8\pi)$ and $\theta_0=1/(3c_0)=8\pi/3$.

\section{The critical triplet and the residual dipole}\label{sec:forward}

\subsection{The free resolvent}

Consider $\Delta^2$ on $L^2(\R^2)$ with domain $H^4(\R^2)$.
We take the principal values of roots and logarithms.
With $\widehat f(\xi)=\int_{\R^2}e^{-ix\cdot\xi}f(x)\,dx$, we have
for $\lambda\in\C\setminus(-\infty,0]$
\[
 R_0(\lambda)f=(\Delta^2+\lambda)^{-1}f=G_\lambda*f,\qquad
 \widehat{R_0(\lambda)f}(\xi)=\frac{\widehat f(\xi)}{|\xi|^4+\lambda},
 \qquad \widehat G_\lambda(\xi)=\frac1{|\xi|^4+\lambda}.
\]
Thus
\begin{equation}\label{fw:eq-green}
 G_\lambda(x)=\frac1{(2\pi)^2}\int_{\R^2}
 \frac{e^{ix\cdot\xi}}{|\xi|^4+\lambda}\,d\xi,\qquad
 g_\lambda=G_\lambda(0)=\frac1{4\pi}\int_0^\infty
 \frac{dt}{t^2+\lambda}=\frac1{8\sqrt\lambda}.
\end{equation}
For $\lambda>0$ and $u\in H^2(\R^2)$ put
\[
 a_{0,\lambda}[u]=\|\Delta u\|_2^2+\lambda\|u\|_2^2
 =\frac1{(2\pi)^2}\int_{\R^2}(|\xi|^4+\lambda)|\widehat u(\xi)|^2\,d\xi .
\]
By the Cauchy--Schwarz inequality,
\[
 \|\widehat u\|_1^2\le
 \int_{\R^2}\frac{d\xi}{|\xi|^4+\lambda}
 \int_{\R^2}(|\xi|^4+\lambda)|\widehat u(\xi)|^2\,d\xi
 =(2\pi)^4g_\lambda a_{0,\lambda}[u].
\]
Hence $\widehat u\in L^1(\R^2)$. Fourier inversion gives a continuous representative of $u$ with
\begin{equation}\label{fw:eq-trace}
 |u(x)|^2\le\|u\|_\infty^2\le\frac{\|\widehat u\|_1^2}{(2\pi)^4}
 \le g_\lambda a_{0,\lambda}[u]\qquad(x\in\R^2).
\end{equation}

Let $x_1,\ldots,x_n\in\R^2$ be distinct and let
$\alpha_1,\ldots,\alpha_n\in\R\setminus\{0\}$. Define
\[
 q[u]=\|\Delta u\|_2^2+\sum_{j=1}^n\alpha_j|u(x_j)|^2,
 \qquad u\in\Dom q=H^2(\R^2).
\]
By \eqref{fw:eq-trace},
\[
 \bigl|q[u]-\|\Delta u\|_2^2\bigr|
 \le\|u\|_\infty^2\sum_j|\alpha_j|
 \le\frac{\sum_j|\alpha_j|}{8\sqrt\lambda}\,a_{0,\lambda}[u]
 =o(1)\,a_{0,\lambda}[u]\qquad(\lambda\to\infty).
\]
For $4\sqrt\lambda\ge\sum_j|\alpha_j|$ this gives
\[
 \tfrac12 a_{0,\lambda}[u]\le q[u]+\lambda\|u\|_2^2
 \le\tfrac32 a_{0,\lambda}[u].
\]
The KLMN theorem \cite{Kato1995Perturbation} shows that $q$ is closed
and bounded below. Let $H$ be the associated self-adjoint operator. Put
\[
 B=\diag(\alpha_1^{-1},\ldots,\alpha_n^{-1}),\qquad
 \Phi_\lambda c=\sum_{j=1}^nc_jG_\lambda(\cdot-x_j),\qquad
 M_\lambda=(G_\lambda(x_i-x_j))_{i,j=1}^n .
\]
Since the $x_j$ are distinct,
\[
 \Phi_\lambda c=0\quad\Longrightarrow\quad
 0=(\Delta^2+\lambda)\Phi_\lambda c=\sum_jc_j\delta_{x_j}
 \quad\Longrightarrow\quad c=0 .
\]
For $\lambda>0$ and $u\in H^2(\R^2)$, Fourier inversion gives
\[
 a_{0,\lambda}(G_\lambda(\cdot-x_j),u)
 =\frac1{(2\pi)^2}\int_{\R^2}e^{ix_j\cdot\xi}\widehat u(\xi)\,d\xi
 =u(x_j).
\]
Hence $a_{0,\lambda}(\Phi_\lambda c,u)=\sum_j\overline c_j u(x_j)$ and
\[
 c^*M_\lambda c=\sum_j\overline c_j(\Phi_\lambda c)(x_j)
 =a_{0,\lambda}[\Phi_\lambda c]>0\qquad(c\ne0).
\]

Let $-\lambda\in\rho(H)$, $u=(H+\lambda)^{-1}f$ and
$c_j=\alpha_j u(x_j)$. Then
\begin{align*}
 (\Delta^2+\lambda)u=f-\sum_j c_j\delta_{x_j}
 &\quad\Longrightarrow\quad u=R_0(\lambda)f-\Phi_\lambda c,\\
 Bc=(u(x_j))_j=\Phi_{\bar\lambda}^*f-M_\lambda c
 &\quad\Longrightarrow\quad (B+M_\lambda)c=\Phi_{\bar\lambda}^*f .
\end{align*}
Thus $\ran(B+M_\lambda)\supset\ran\Phi_{\bar\lambda}^*
=(\ker\Phi_{\bar\lambda})^\perp=\C^n$.
Solving for $c$ gives the resolvent formula
\cite{Albeverio2005Solvable,Posilicano2008Extensions}
\begin{equation}\label{fw:eq-site-resolvent}
 (H+\lambda)^{-1}
 =R_0(\lambda)-\Phi_\lambda(B+M_\lambda)^{-1}\Phi_{\bar\lambda}^* .
\end{equation}
For $e\in\Sph$ put $\xi_e=\xi\cdot e$ and
\begin{align*}
 D_\lambda&=-\partial_eG_\lambda,&
 D_{h,\lambda}&=\frac{G_\lambda(\cdot-he)-G_\lambda(\cdot+he)}{2h},\\
 E_\lambda&=\partial_e^2G_\lambda,&
 E_{h,\lambda}&=\frac{G_\lambda(\cdot-he)+G_\lambda(\cdot+he)-2G_\lambda}{h^2}.
\end{align*}

\begin{lemma}\label{fw:lem-kernel}
Uniformly for $e\in\Sph$, $0<h<1$ and $\lambda$ in a compact subset of
$\C\setminus(-\infty,0]$, we have
\begin{gather}
 G_\lambda\in H^2,\qquad D_\lambda\in H^1\setminus H^2,\qquad
 E_\lambda\in L^2\setminus H^1,\label{fw:eq-regularity}\\
 \|D_{h,\lambda}-D_\lambda\|_2+\|E_{h,\lambda}-E_\lambda\|_2\le Ch,
 \label{fw:eq-diff}\\
 \|G_\lambda\|_{H^1}+\|D_{h,\lambda}\|_{H^1}\le C,\qquad
 \|E_{h,\lambda}\|_{H^1}\le C(1+\Lh)^{1/2}.\label{fw:eq-H1}
\end{gather}
Let $\ell_\lambda=\gamma_E-\log2+\tfrac14\log\lambda$, where
$\gamma_E$ is Euler's constant. For $0<r\le1$,
\begin{equation}\label{fw:eq-local}
\begin{aligned}
 G_\lambda(re)
 &=g_\lambda+c_0r^2(\log r+\ell_\lambda-1)
    -\frac{\sqrt\lambda}{512}r^4\\
 &\quad+\frac{\lambda r^6}{4608\pi}
          \left(\frac{11}{6}-\ell_\lambda-\log r\right)+R_\lambda(r),
 & |R_\lambda(r)|+|rR_\lambda'(r)|&\le Cr^8 .
\end{aligned}
\end{equation}
In particular, $G_\lambda(x)-c_0|x|^2\log|x|$ is $C^3$ near zero.
Moreover, for $j=1,2$,
\begin{equation}\label{fw:eq-moments}
 \frac1{(2\pi)^2}\int_{\R^2}\xi_e^{2j}
 \left(\frac1{|\xi|^4+\lambda}-\frac1{|\xi|^4+1}\right)d\xi
 =
 \begin{cases}
 -\log\lambda/(16\pi),&j=1,\\
 3(1-\sqrt\lambda)/64,&j=2.
 \end{cases}
\end{equation}
\end{lemma}

\begin{proof}
For $j=0,1,2$ and $k\ge0$, polar coordinates give
\[
 \|\partial_e^jG_\lambda\|_{H^k}^2
 \asymp\int_0^\infty\frac{r^{2j+1}(1+r^2)^k}{(1+r^4)^2}\,dr
 <\infty\quad\Longleftrightarrow\quad j+k<3 .
\]
This proves \eqref{fw:eq-regularity}. For $r=|\xi|$,
\[
 |h\xi_e-\sin(h\xi_e)|\le C\min\{(hr)^3,hr\},\qquad
 |h^2\xi_e^2-4\sin^2(h\xi_e/2)|\le C\min\{(hr)^4,(hr)^2\}.
\]
Since $|r^4+\lambda|\asymp1+r^4$, Plancherel's theorem yields
\[
 \begin{aligned}
 &\|D_{h,\lambda}-D_\lambda\|_2^2+\|E_{h,\lambda}-E_\lambda\|_2^2\\
 &\qquad\le C\sum_{j=1}^2\left(
 h^4\int_0^{1/h}\frac{r^{2j+5}}{(1+r^4)^2}\,dr
 +\int_{1/h}^\infty\frac{r^{2j+1}}{(1+r^4)^2}\,dr\right)\le Ch^2 .
 \end{aligned}
\]
The identities
\[
 (r^4+\lambda)\widehat D_{h,\lambda}(\xi)=-i\,\frac{\sin(h\xi_e)}h,
 \qquad
 (r^4+\lambda)\widehat E_{h,\lambda}(\xi)
 =-\frac4{h^2}\sin^2\frac{h\xi_e}2
\]
give $|\widehat D_{h,\lambda}|\le|\widehat D_\lambda|$ and
$|\widehat E_{h,\lambda}|\le\min\{r^2,4h^{-2}\}/|r^4+\lambda|$. By Plancherel's theorem,
$\|D_{h,\lambda}\|_{H^1}\le\|D_\lambda\|_{H^1}$ and
\begin{align*}
 \|E_{h,\lambda}\|_{H^1}^2
 &\le C\int_0^\infty
 \frac{r(1+r^2)\min\{r^4,h^{-4}\}}{(1+r^4)^2}\,dr\\
 &\le C'\left(1+\int_1^{1/h}\frac{dr}r
       +h^{-4}\int_{1/h}^\infty\frac{dr}{r^5}\right)
 =C'(1+\Lh+\tfrac14)\le C''(1+\Lh).
\end{align*}

Put $m_\pm=e^{\pm i\pi/4}\lambda^{1/4}$. We have $\Re m_\pm>0$ and $m_\pm^2=\pm i\sqrt\lambda$. Thus
\[
 \frac1{|\xi|^4+\lambda}
 =\frac1{2i\sqrt\lambda}
 \left(\frac1{|\xi|^2+m_-^2}-\frac1{|\xi|^2+m_+^2}\right).
\]
Fourier inversion \cite{Tokmagambetov2026Scalar} gives
\[
 4\pi i\sqrt\lambda\,G_\lambda(re)=K_0(m_-r)-K_0(m_+r).
\]
Since $\log(m_\pm r/2)+\gamma_E=\log r+\ell_\lambda\pm i\pi/4$,
the series in \cite[\S10.31]{NIST2026DLMF} takes the form
\[
 K_0(m_\pm r)=
 \sum_{n=0}^\infty\frac{(\pm i\sqrt\lambda\,r^2/4)^n}{(n!)^2}
 \left(\sum_{\nu=1}^n\frac1\nu-\log r-\ell_\lambda\mp\frac{i\pi}4\right).
\]
Separating the terms with $n=2k$ and $n=2k+1$, we obtain
\[
 G_\lambda(re)=\frac1{8\sqrt\lambda}
 \sum_{k=0}^\infty\frac{(-\lambda r^4/16)^k}{((2k)!)^2}
 \left[1+\frac{\sqrt\lambda\,r^2}{\pi(2k+1)^2}
 \left(\log r+\ell_\lambda-\sum_{\nu=1}^{2k+1}\frac1\nu\right)\right].
\]
The terms $k=0,1$ give $G_\lambda(re)-R_\lambda(r)$ in \eqref{fw:eq-local}.
For $0\le j\le3$, termwise differentiation of the remaining series
gives, locally uniformly in $\lambda$,
\[
 \left|(r\partial_r)^jR_\lambda(r)
       -\frac{8^j\lambda^{3/2}r^8}{8\cdot4^4(4!)^2}\right|
 \le C(1+|\log r|)\sum_{n=5}^\infty\frac{n^{j+1}(Cr^2)^n}{(n!)^2}
 \le C'r^{10}(1+|\log r|).
\]
Hence $R_\lambda^{(j)}(r)=O(r^{8-j})$ for $0\le j\le3$ and
$G_\lambda(x)-c_0|x|^2\log|x|$ is $C^3$ near $0$.

For $j=1,2$,
\[
 \xi_e^{2j}(\widehat G_\lambda-\widehat G_1)(\xi)
 =\frac{(1-\lambda)\xi_e^{2j}}{(|\xi|^4+\lambda)(|\xi|^4+1)}
 =O(|\xi|^{2j-8})\qquad(|\xi|\to\infty).
\]
Thus Fourier inversion and \eqref{fw:eq-local} give
\begin{align*}
 \frac1{(2\pi)^2}\int_{\R^2}\xi_e^{2j}
 (\widehat G_\lambda-\widehat G_1)(\xi)\,d\xi
 &=(-1)^j\partial_e^{2j}(G_\lambda-G_1)(0)\\
 &=\begin{cases}
 -2c_0(\ell_\lambda-\ell_1)=-\dfrac{\log\lambda}{16\pi},&j=1,\\[4pt]
 \dfrac{4!(1-\sqrt\lambda)}{512}=\dfrac{3(1-\sqrt\lambda)}{64},&j=2.
 \end{cases}
\end{align*}
This proves \eqref{fw:eq-moments}.
\end{proof}

\subsection{Even and odd parts}

Write $x_0=z$, $x_\pm=x_0\pm he$ and
$(t_\lambda,v_\lambda)=(G_\lambda(he),G_\lambda(2he))$. As in \cite{Tokmagambetov2026Scalar},
$B=\diag(b_o,b_c,b_o)$ is independent of $\lambda$, with
\begin{equation}\label{fw:eq-strengths}
 b_c(h)=t_1-g_1+\beta h^2,\qquad
 b_o(h)=2t_1-v_1-g_1-2\beta h^2+\tfrac12\vartheta h^4 .
\end{equation}
Writing $f^z=f(\cdot-z)$, we obtain
$G_\lambda^{x_\pm}=G_\lambda^z\pm hD_{h,\lambda}^z+\tfrac12h^2E_{h,\lambda}^z$. Thus
\begin{equation}\label{fw:eq-C}
 \begin{aligned}
 \Phi_\lambda&=(G_\lambda^{x_-},G_\lambda^{x_0},G_\lambda^{x_+})
 =V_{h,\lambda}C_h,\qquad
 V_{h,\lambda}=(G_\lambda^z,D_{h,\lambda}^z,E_{h,\lambda}^z),\\
 C_h&=\begin{pmatrix}1&1&1\\-h&0&h\\h^2/2&0&h^2/2\end{pmatrix},
 \qquad \det C_h=h^3 .
 \end{aligned}
\end{equation}
Direct multiplication gives
\begin{equation}\label{fw:eq-blocks}
 K_{h,\lambda}=C_h^{-T}(B+M_\lambda)C_h^{-1}
 =\begin{pmatrix}
 A_{h,11}&0&A_{h,12}\\
 0&k_{h,\lambda}&0\\
 A_{h,12}&0&A_{h,22}
 \end{pmatrix},
\end{equation}
where $A_{h,ij}$ are the entries of the symmetric matrix $A_{h,\lambda}$ and
\begin{equation}\label{fw:eq-Ah}
\begin{aligned}
 A_{h,11}&=b_c+g_\lambda,&
 A_{h,12}&=\frac{2(t_\lambda-g_\lambda-b_c)}{h^2},\\
 A_{h,22}&=\frac{2b_o+4b_c+6g_\lambda-8t_\lambda+2v_\lambda}{h^4},&
 k_{h,\lambda}&=\frac{b_o+g_\lambda-v_\lambda}{2h^2}.
\end{aligned}
\end{equation}
Thus, for $U_{h,\lambda}=(G_\lambda^z,E_{h,\lambda}^z)$,
\eqref{fw:eq-site-resolvent} becomes
\begin{equation}\label{fw:eq-exact-resolvent}
 (H_h+\lambda)^{-1}=R_0(\lambda)
 -U_{h,\lambda}A_{h,\lambda}^{-1}U_{h,\bar\lambda}^*
 -k_{h,\lambda}^{-1}D_{h,\lambda}^z(D_{h,\bar\lambda}^z)^* .
\end{equation}

\begin{lemma}\label{fw:lem-blocks}
Let $(\beta,\vartheta)$ range over a compact set $\mathcal K\subset\R^2$
and $\lambda$ over a compact subset of $(0,\infty)$. Uniformly as
$h\downarrow0$,
\begin{equation}\label{fw:eq-signs}
 b_c=-c_0h^2\Lh+O(h^2),\qquad b_o=2c_0h^2\Lh+O(h^2).
\end{equation}
Put
\begin{equation}\label{fw:eq-Alimit}
\begin{aligned}
 A_\lambda&=\begin{pmatrix}
 g_\lambda&-2\beta+\dfrac{\log\lambda}{16\pi}\\[4pt]
 -2\beta+\dfrac{\log\lambda}{16\pi}&
 \vartheta+\dfrac3{64}(1-\sqrt\lambda)
 \end{pmatrix},\\
 \kappa_\lambda(\beta)&=
 c_0\left(3-3\gamma_E-\log2-\tfrac12\log\lambda\right)-\beta .
\end{aligned}
\end{equation}
The remainders $B_h=A_{h,\lambda}-A_\lambda$ and
$r_h=k_{h,\lambda}-3c_0\Lh-\kappa_\lambda(\beta)$ satisfy
\begin{equation}\label{fw:eq-explicit}
\begin{aligned}
 (B_h)_{11}&=b_c,&
 (B_h)_{12}&=-\frac{\sqrt\lambda-1}{256}h^2+O(h^4(1+\Lh)),\\
 (B_h)_{22}&=\frac{5(\lambda-1)}{192\pi}h^2\Lh+O(h^2),&
 r_h&=\left(\frac7{512}+\frac{\sqrt\lambda}{64}+\frac\vartheta4\right)h^2
       +O(h^4(1+\Lh)).
\end{aligned}
\end{equation}
For $j=0,1$,
\begin{gather}
 \|(h\partial_h)^jB_h\|\le Ch^2(1+\Lh),\qquad
 |(h\partial_h)^jr_h|\le Ch^2,\label{fw:eq-blockder}\\
 \partial_\beta B_h=\diag(h^2,0),\qquad
 \partial_\vartheta B_h=0,\qquad
 \partial_\beta r_h=0,\qquad \partial_\vartheta r_h=h^2/4 .
 \label{fw:eq-blockpar}
\end{gather}
\end{lemma}

\begin{proof}
Equation \eqref{fw:eq-signs} follows from \eqref{fw:eq-local} at
$\lambda=1$. Write $f(r)=(G_\lambda-G_1)(re)$. Substitution of
\eqref{fw:eq-strengths} in \eqref{fw:eq-Ah} gives
\begin{align*}
 A_{h,12}&=-2\beta+2h^{-2}(f(h)-f(0)),\\
 A_{h,22}&=\vartheta+h^{-4}(6f(0)-8f(h)+2f(2h)),\\
 k_{h,\lambda}
 &=\frac{2t_1-v_1-g_1+g_\lambda-v_\lambda}{2h^2}
   -\beta+\tfrac14\vartheta h^2 .
\end{align*}
By \eqref{fw:eq-local}, the terms in $r^2\log r$ cancel and
\[
 f(r)-f(0)=\frac{\log\lambda}{32\pi}r^2
 +\frac{1-\sqrt\lambda}{512}r^4
 -\frac{\lambda-1}{4608\pi}r^6\log r+O(r^6).
\]
The quadratic terms in $2(f(2h)-f(0))-8(f(h)-f(0))$ cancel. Thus
\begin{align*}
 \frac{6f(0)-8f(h)+2f(2h)}{h^4}
 &=\frac{(2^5-8)(1-\sqrt\lambda)}{512}
 +\frac{(2^7-8)(\lambda-1)}{4608\pi}h^2\Lh+O(h^2),\\
 \frac{2t_1-v_1-g_1+g_\lambda-v_\lambda}{2h^2}-\beta
 &=3c_0\Lh+\kappa_\lambda(\beta)
 +\frac{14+16\sqrt\lambda}{1024}h^2+O(h^4(1+\Lh)).
\end{align*}
This proves \eqref{fw:eq-explicit}. For $c\in\{1,2\}$,
$\mu\in\{1,\lambda\}$ and $k\in\{2,4\}$, \eqref{fw:eq-local} gives
\[
 h\partial_h(h^j\Lh)=h^j(j\Lh-1),\qquad
 \left|h\partial_h\frac{R_\mu(ch)}{h^k}\right|
 \le\frac{ch|R_\mu'(ch)|+k|R_\mu(ch)|}{h^k}\le Ch^{8-k}.
\]
Hence \eqref{fw:eq-blockder} holds. By \eqref{fw:eq-strengths},
$\partial_\beta(b_c,b_o)=(h^2,-2h^2)$ and
$\partial_\vartheta(b_c,b_o)=(0,h^4/2)$.
Now \eqref{fw:eq-Ah} and \eqref{fw:eq-Alimit} give \eqref{fw:eq-blockpar}.
\end{proof}

\subsection{The limit and the first correction}

We bound the remainder in \cite{Tokmagambetov2026Scalar} uniformly
for $(\beta,\vartheta)\in\mathcal K$.

\begin{theorem}\label{fw:thm-forward}
Let $\Lambda,\kappa_0>0$ satisfy
\begin{equation}\label{eq:joint-shift}
 \sup_{(\beta,\vartheta)\in\mathcal K}\vartheta
 +\tfrac3{64}(1-\sqrt\Lambda)\le-\kappa_0 .
\end{equation}
There exists $h_0=h_0(\mathcal K,\Lambda)>0$ such that
\textup{(i)}--\textup{(iii)} hold uniformly for
$(z,e,\beta,\vartheta)\in\R^2\times\Sph\times\mathcal K$ and $0<h<h_0$.
\begin{enumerate}
\item We have $H_h\ge-\Lambda$ and
\begin{equation}\label{fw:eq-weak-coercivity}
 q_h[u]+\Lambda\|u\|_2^2
 \ge c\,\frac{h^2}{\Lh}\|u\|_{H^2}^2,\qquad u\in H^2(\R^2).
\end{equation}
\item There is a self-adjoint operator $H_*\ge-\Lambda$ with
$\Dom H_*\not\subset H^1(\R^2)$ such that, for
$\lambda\notin\R$ or $\lambda>\Lambda$,
\begin{equation}\label{fw:eq-limit-resolvent}
 (H_h+\lambda)^{-1}\longrightarrow R_*(\lambda)
 =(H_*+\lambda)^{-1}
 =R_0(\lambda)-U_\lambda A_\lambda^{-1}U_{\bar\lambda}^*,
 \qquad U_\lambda=(G_\lambda^z,E_\lambda^z),
\end{equation}
in operator norm.
\item For each fixed $\lambda>\Lambda$,
\begin{equation}\label{fw:eq-leading}
 \left\|(H_h+\lambda)^{-1}-R_*(\lambda)
       +\frac{\theta_0}{\Lh}D_\lambda^z(D_\lambda^z)^*\right\|
 \le C(\Lh^{-2}+h).
\end{equation}
Consequently, as $h\downarrow0$,
\begin{equation}\label{fw:eq-sharp-norm}
 \begin{aligned}
 \Lh\bigl((H_h+\lambda)^{-1}-R_*(\lambda)\bigr)
 &\longrightarrow-\theta_0D_\lambda^z(D_\lambda^z)^*,\\
 \Lh\|(H_h+\lambda)^{-1}-R_*(\lambda)\|
 &\longrightarrow\frac1{6\lambda}.
 \end{aligned}
\end{equation}
\end{enumerate}
\end{theorem}

\begin{proof}
(i) By Lemma~\ref{fw:lem-blocks} and \eqref{eq:joint-shift}, for small $h$,
\[
 b_o>0>b_c,\quad k_{h,\Lambda}>0,\quad
 \det A_{h,\Lambda}=\det A_\Lambda+O(h^2\Lh)
 \le-\tfrac12\kappa_0g_\Lambda .
\]
Let $Q_o$ be the principal submatrix of $Q=B+M_\Lambda$ corresponding
to $x_\pm$. By $|v_\Lambda|\le g_\Lambda$ and \eqref{fw:eq-C}--\eqref{fw:eq-Ah},
\begin{align*}
 Q_o&=\begin{pmatrix}b_o+g_\Lambda&v_\Lambda\\v_\Lambda&b_o+g_\Lambda\end{pmatrix}
 \ge(b_o+g_\Lambda-|v_\Lambda|)I\ge b_oI>0,\\
 \det Q_o&=(b_o+g_\Lambda-v_\Lambda)(b_o+g_\Lambda+v_\Lambda)
 =2h^2k_{h,\Lambda}(b_o+g_\Lambda+v_\Lambda),\\
 \det Q&=(\det C_h)^2\det K_{h,\Lambda}
 =h^6k_{h,\Lambda}\det A_{h,\Lambda}.
\end{align*}
The Schur complement $S_h$ of $Q_o$ therefore satisfies
\begin{equation}\label{fw:eq-schur}
 \frac{S_h}{h^4}=\frac{\det Q}{h^4\det Q_o}
 =\frac{\det A_{h,\Lambda}}{2(b_o+g_\Lambda+v_\Lambda)}
 \longrightarrow\frac{\det A_\Lambda}{4g_\Lambda}<0 .
\end{equation}
Set $a_+[u]=a_{0,\Lambda}[u]+b_o^{-1}(|u(x_-)|^2+|u(x_+)|^2)$.
By the Woodbury identity,
\[
 \sup_{u\ne0}\frac{|u(x_0)|^2}{a_+[u]}
 =g_\Lambda-(t_\Lambda,t_\Lambda)Q_o^{-1}
   \binom{t_\Lambda}{t_\Lambda}
 =g_\Lambda-\frac{2t_\Lambda^2}{b_o+g_\Lambda+v_\Lambda}
 =S_h-b_c .
\]
Since $b_c<0$, \eqref{fw:eq-signs} and \eqref{fw:eq-schur} yield
\[
 q_h[u]+\Lambda\|u\|_2^2
 =a_+[u]-\frac{|u(x_0)|^2}{|b_c|}
 \ge\frac{-S_h}{|b_c|}a_+[u]
 \ge c\,\frac{h^2}{\Lh}\|u\|_{H^2}^2 .
\]

(ii) For $\lambda\ge\Lambda$, \eqref{eq:joint-shift} gives
$\det A_\lambda\le-\kappa_0g_\lambda<0$. If $\Im\lambda\ne0$ and
$0\ne c\in\C^2$, then by \eqref{fw:eq-green} and \eqref{fw:eq-moments},
\[
 \frac{\Im(c^*A_\lambda c)}{\Im\lambda}
 =-\frac1{(2\pi)^2}\int_{\R^2}
   \frac{|c_1-c_2\xi_e^2|^2}{\bigl||\xi|^4+\lambda\bigr|^2}\,d\xi
 =-\|U_\lambda c\|_2^2<0 .
\]
Thus $\ker A_\lambda=\{0\}$ in both cases. By \eqref{fw:eq-local},
Lemma~\ref{fw:lem-blocks} also holds for fixed $\lambda\notin\R$.
Together with \eqref{fw:eq-diff} it gives
\[
 \|U_{h,\lambda}-U_\lambda\|=O(h),\qquad
 \|A_{h,\lambda}^{-1}-A_\lambda^{-1}\|=O(h^2\Lh),\qquad
 \frac{\|D_{h,\lambda}\|_2^2}{|k_{h,\lambda}|}=O(\Lh^{-1}).
\]
The same bounds hold for $\bar\lambda$. Hence \eqref{fw:eq-exact-resolvent}
and \eqref{fw:eq-limit-resolvent} give
$\|(H_h+\lambda)^{-1}-R_*(\lambda)\|\le C(h+h^2\Lh+\Lh^{-1})\to0$.

For $\mu>\Lambda$, part~(i) gives
$0\le(H_h+\mu)^{-1}\le(\mu-\Lambda)^{-1}I$.
Thus $0\le R_*(\mu)\le(\mu-\Lambda)^{-1}I$.
Also,
\[
 R_*(\mu)f=0\ \Longrightarrow\
 R_0(\mu)f\in\ran U_\mu\ \Longrightarrow\
 f\in L^2\cap\Span\{\delta_z,\partial_e^2\delta_z\}=\{0\}.
\]
Hence $H_*=R_*(\mu)^{-1}-\mu$ is self-adjoint and $H_*\ge-\Lambda$. The resolvent identity gives, as $h\downarrow0$,
\[
 R_*(\lambda)[I+(\lambda-\mu)R_*(\mu)]=R_*(\mu)
 \quad\Longrightarrow\quad R_*(\lambda)=(H_*+\lambda)^{-1}.
\]
The same proof applies if $\lambda>0$ and $\det A_\lambda\ne0$.
As $U_\mu^*$ is onto, take $f$ with $U_\mu^*f=A_\mu(0,1)^T$.
By \eqref{fw:eq-regularity},
\[
 R_*(\mu)f=R_0(\mu)f-E_\mu^z\in\Dom H_*\setminus H^1 .
\]

(iii) Fix $\lambda>\Lambda$. By Lemmas~\ref{fw:lem-kernel}
and~\ref{fw:lem-blocks},
\begin{align*}
 \|U_{h,\lambda}-U_\lambda\|+\|D_{h,\lambda}^z-D_\lambda^z\|_2&=O(h),\\
 \|A_{h,\lambda}^{-1}B_h A_\lambda^{-1}\|
 =\|A_{h,\lambda}^{-1}-A_\lambda^{-1}\|&=O(h^2\Lh),\\
 k_{h,\lambda}^{-1}=(3c_0\Lh+O(1))^{-1}
 &=\theta_0\Lh^{-1}+O(\Lh^{-2}).
\end{align*}
Insert these estimates in \eqref{fw:eq-exact-resolvent} to obtain \eqref{fw:eq-leading}.
It follows that
\[
 \left\|\Lh\bigl((H_h+\lambda)^{-1}-R_*(\lambda)\bigr)
       +\theta_0D_\lambda^z(D_\lambda^z)^*\right\|
 \le C(\Lh^{-1}+h\Lh)\longrightarrow0 .
\]
This gives \eqref{fw:eq-sharp-norm}, since
\[
 \theta_0\|D_\lambda^z(D_\lambda^z)^*\|
 =\theta_0\|D_\lambda\|_2^2
 =\frac{\theta_0}{4\pi}\int_0^\infty\frac{r^3\,dr}{(r^4+\lambda)^2}
 =\frac{\theta_0}{16\pi\lambda}=\frac1{6\lambda}.\qedhere
\]
\end{proof}

\begin{remark}
For fixed $\lambda>\Lambda$ we can sharpen \eqref{fw:eq-weak-coercivity}. The asymptotic formula in \cite{Tokmagambetov2026Scalar} gives
\[
 0<c_\lambda h^2\le
 \inf_{0\ne u\in H^2(\R^2)}
 \frac{q_h[u]+\lambda\|u\|_2^2}{a_{0,\lambda}[u]}
 \le C_\lambda h^2\longrightarrow0 .
\]
As $a_{0,\lambda}[u]\asymp\|u\|_{H^2}^2$, it follows that
$q_h[u]+\lambda\|u\|_2^2\ge c'_\lambda h^2\|u\|_{H^2}^2$.

The exterior traces are smooth functions of $z$ away from $\Gamma$.
We show that $z\mapsto R_*(\lambda)$ has no directional derivative
along $e$ in operator norm. Fix $z_0\in\R^2$.
For $f=(\Delta^2+\lambda)\varphi$, $\varphi\in C_c^\infty(\R^2)$,
\eqref{fw:eq-limit-resolvent} gives
\[
 U_\lambda^*f=(\varphi(z),\partial_e^2\varphi(z))^T,\qquad
 R_*(\lambda)f=\varphi-U_\lambda A_\lambda^{-1}U_\lambda^*f .
\]
Thus $U_\lambda^*C_c^\infty(\R^2)=\C^2$. Choose $\varphi(x)=(A_\lambda)_{12}
+\tfrac12(A_\lambda)_{22}(e\cdot(x-z_0))^2$ near $z_0$.
For $z=z_0+te$ and small $|t|$ we get
$A_\lambda^{-1}U_\lambda^*f=(0,1)^T+\tfrac12t^2(A_\lambda)_{22}A_\lambda^{-1}(1,0)^T$. Hence
\begin{align*}
 \left.(e\cdot\nabla_z)(R_*(\lambda)f)\right|_{z=z_0}
 &=-\left.(e\cdot\nabla_z)E_\lambda^z\right|_{z=z_0}
 =\partial_e^3G_\lambda^{z_0}\quad\text{in }\mathcal D'(\R^2),\\
 \|\partial_e^3G_\lambda^{z_0}\|_2^2
 &=\frac1{(2\pi)^2}\int_{\R^2}
 \frac{|\xi\cdot e|^6\,d\xi}{(|\xi|^4+\lambda)^2}
 =\frac5{32\pi}\int_0^\infty\frac{r^7\,dr}{(r^4+\lambda)^2}=\infty .
\end{align*}
\end{remark}

\section{Joint recovery up to the collision}\label{sec:joint}

\subsection{Parameters and observations}

Let $\gamma$ be a nonempty open arc of $\Gamma=\partial B(0,R)$,
$R>0$. Write $\nu$ for the outward unit normal and $d\sigma$ for arc
length. Then $\nu(x)=x/R$ on $\Gamma$. Set
$\mathcal Tu=(u,\partial_\nu u)|_\gamma$ and
$\Y=L^2(\gamma,d\sigma;\R)^2$.

Let $K\subset B(0,R)$ be nonempty and compact. Let $I_\beta$ and
$I_\vartheta$ be nonempty compact intervals in $\R$.
On $\mathcal P=K\times\RP\times I_\beta\times I_\vartheta$ define
\begin{equation}\label{eq:joint-pmetric}
 d_{\mathcal P}(p,p')^2
 =|z-z'|^2+\min_{\pm}|e\pm e'|^2+(\beta-\beta')^2+(\vartheta-\vartheta')^2 .
\end{equation}
We take derivatives in $B(0,R)\times\RP\times\R^2$.
Write $e=(\cos\phi,\sin\phi)$ and $e'=(\cos\phi',\sin\phi')$.
For $|\phi-\phi'|<\pi/2$ we have
\[
 \frac4{\pi^2}|\phi-\phi'|^2
 \le4\sin^2\frac{\phi-\phi'}2
 =2(1-|e\cdot e'|)=\min_{\pm}|e\pm e'|^2
 \le|\phi-\phi'|^2 .
\]

Choose a compact set $\mathcal K\subset\R^2$ such that
$I_\beta\times I_\vartheta\subset\operatorname{int}\mathcal K$.
Let $\Lambda$ satisfy \eqref{eq:joint-shift} and set $\lambda=\Lambda+1$.
By Theorem~\ref{fw:thm-forward} and \eqref{fw:eq-Alimit}, for all
$(\beta,\vartheta)\in\mathcal K$ and all small $h$,
\begin{align*}
 \max\{\|(H_h+\lambda)^{-1}\|,\|R_*(\lambda)\|\}&\le(\lambda-\Lambda)^{-1}=1,\\
 \det A_\lambda&=g_\lambda\bigl(\vartheta+\tfrac3{64}(1-\sqrt\lambda)\bigr)
 -\bigl(2\beta-\tfrac{\log\lambda}{16\pi}\bigr)^2
 \le-\kappa_0g_\lambda<0 .
\end{align*}
We omit the subscript $\lambda$ below. For real $u,\psi$ smooth near $\Gamma$,
the two-sided trace of $u(x)\psi(y)$ maps the single- and double-layer
densities $(f,g)\in\Y$ to
\[
 (\mathcal Tu)(\mathcal T\psi)^*(f,g)
 =\left.\binom{u}{\partial_\nu u}\right|_\gamma
 \int_\gamma(\psi f+\partial_\nu\psi\,g)\,d\sigma .
\]
Set
\[
 w_z=\mathcal TG^z,\qquad (d,v)=\mathcal T(D^z,E^z),\qquad
 (d_h,v_h)=\mathcal T(D_h^z,E_h^z),\qquad
 U=(w_z,v),\quad U_h=(w_z,v_h).
\]
Taking traces in \eqref{fw:eq-exact-resolvent} and
\eqref{fw:eq-limit-resolvent}, we obtain
\begin{equation}\label{eq:joint-exactresponse}
 F_h(p)=-U_hA_h^{-1}U_h^*-k_h^{-1}d_hd_h^*,\qquad
 F_0(p)=-UA^{-1}U^* .
\end{equation}
Both $F_h$ and $F_0$ are even in $e$ since $d_h,d$ are odd and
$v_h,v$ are even. For smooth potentials see Section~\ref{sm:sec-transfer}.

\subsection{Differentiability at zero spacing}

Choose an open neighbourhood $\mathcal N$ of $\mathcal P$ with
$\mathcal N\Subset B(0,R)\times\RP\times\operatorname{int}\mathcal K$.

\begin{lemma}\label{lem:joint-traces}
Uniformly for $p\in\mathcal N$, $j=0,1$ and $|\alpha|\le1$,
\begin{equation}\label{eq:joint-traceder}
 \|(h\partial_h)^jD_p^\alpha(d_h-d)\|_\Y+
 \|(h\partial_h)^jD_p^\alpha(v_h-v)\|_\Y\le Ch^2 .
\end{equation}
\end{lemma}

\begin{proof}
Let $w(t)=w_{z+te}$. For some $t_0>0$,
\[
 \inf_{p\in\mathcal N,\,|t|\le t_0}\dist(z+te,\Gamma)>0,\qquad
 \sup_{p\in\mathcal N,\,|t|\le t_0}\|D_p^\alpha w^{(k)}(t)\|_\Y\le C_{\alpha,k}
 \quad(k\ge0).
\]
We have $d=w'(0)$, $v=w''(0)$ and
\[
 d_h=\tfrac12\int_{-1}^1w'(ht)\,dt,\qquad
 v_h=\int_{-1}^1(1-|t|)w''(ht)\,dt .
\]
Differentiation under the integral sign and Taylor's formula give
\[
 (h\partial_h)^jD_p^\alpha(d_h-d,v_h-v)
 =\frac{2^jh^2}{12}\,D_p^\alpha\bigl(2w^{(3)}(0),w^{(4)}(0)\bigr)
 +O(h^4).\qedhere
\]
\end{proof}

\begin{lemma}\label{lem:joint-compactification}
For some $s_1>0$, $\mathscr F$ extends to a $C^1$ map on
$\mathcal N\times(-s_1,s_1)$ into the self-adjoint operators of finite rank
with the operator norm. For $0<s<s_1$ we have
\begin{equation}\label{eq:joint-remainderder}
 \begin{gathered}
 \mathcal R(p,s)=\mathscr F(p,s)-F_0(p)+\theta_0s\,dd^*,\\
 \sup_{p\in\mathcal N}
 \bigl(\|\mathcal R(p,s)\|+\|D_p\mathcal R(p,s)\|
       +s\|\partial_s\mathcal R(p,s)\|\bigr)\le Cs^2 .
 \end{gathered}
\end{equation}
\end{lemma}

\begin{proof}
Since $h=e^{-1/s}$, we have $\Lh=1/s$ and
$\partial_s=(dh/ds)\partial_h=s^{-2}h\partial_h$.
For $X\in\{B_h,r_h,d_h-d,v_h-v\}$, estimates
\eqref{fw:eq-blockder}, \eqref{fw:eq-blockpar} and
\eqref{eq:joint-traceder} give
\[
 \|X\|+\|D_pX\|+\|\partial_sX\|
 \le Ch^2\Lh(1+s^{-2})
 =Ce^{-2/s}(s^{-1}+s^{-3})=o(s^N)\qquad(N>0).
\]
Extending $X$ by zero for $s\le0$ gives a $C^1$ function. For the even part,
\[
 \left.
 \begin{aligned}
 U_h-U&=(0,v_h-v),\\
 A_h^{-1}-A^{-1}&=-A_h^{-1}B_hA^{-1}
 \end{aligned}
 \right\}
 \quad\Longrightarrow\quad
 -U_hA_h^{-1}U_h^*=F_0+o(s^N)\quad\text{in }C^1 .
\]
For the odd part use
\begin{equation}\label{eq:joint-oddreciprocal}
 k_h^{-1}=\frac{s}{3c_0+s(\kappa(\beta)+r_h)}
 =\theta_0s-s^2\frac{\theta_0(\kappa(\beta)+r_h)}
                        {3c_0+s(\kappa(\beta)+r_h)} .
\end{equation}
Choose $s_1$ so that $3c_0+s(\kappa(\beta)+r_h)\ge3c_0/2$ for $|s|<s_1$.
Thus the last fraction in \eqref{eq:joint-oddreciprocal} has bounded
$C^1$ norm. By \eqref{eq:joint-exactresponse}, $\mathscr F$ extends
to $|s|<s_1$ as a $C^1$ map satisfying \eqref{eq:joint-remainderder}
for $0<s<s_1$.
\end{proof}

\subsection{Independence of the traces}

\begin{lemma}\label{lem:joint-jets}
If $z_1,\ldots,z_N\in B(0,R)$ are distinct, then the traces
$\mathcal T\partial^\alpha G^{z_j}$, $1\le j\le N$, $|\alpha|\le2$,
are linearly independent in $\Y$.
\end{lemma}

\begin{proof}
Let $\Omega=\R^2\setminus\overline{B(0,R)}$ and suppose
\[
 u=\sum_{j=1}^N\sum_{|\alpha|\le2}c_{j,\alpha}\partial^\alpha G^{z_j},
 \qquad c_{j,\alpha}\in\R,\qquad \mathcal Tu=0 .
\]
By analyticity on $\Gamma$, $(u,\partial_\nu u)|_\Gamma=(0,0)$. In $\Omega$,
$(\Delta^2+\lambda)u=0$. Since $K_0$ and its derivatives decay
exponentially \cite[\S10.40]{NIST2026DLMF}, integration by parts gives
\[
 0=\int_\Omega u(\Delta^2+\lambda)u
 =\|\Delta u\|_{L^2(\Omega)}^2+\lambda\|u\|_{L^2(\Omega)}^2 .
\]
Hence $u=0$ in $\Omega$ and, by analytic continuation, in
$\R^2\setminus\{z_1,\ldots,z_N\}$. Since $u\in L^2(\R^2)$,
\[
 0=(\Delta^2+\lambda)u
 =\sum_{j=1}^N\sum_{|\alpha|\le2}c_{j,\alpha}\partial^\alpha\delta_{z_j}.
\]
Fix $j$ and choose $\chi_j\in C_c^\infty(\R^2)$ equal to $1$ near $z_j$
and to $0$ near every $z_i$ with $i\ne j$. For $|\alpha|,|\mu|\le2$,
\[
 \left\langle\partial^\mu\delta_{z_i},
 \chi_j(x)\frac{(z_j-x)^\alpha}{\alpha!}\right\rangle
 =(-1)^{|\mu|}\left.\partial^\mu
 \left(\chi_j(x)\frac{(z_j-x)^\alpha}{\alpha!}\right)\right|_{x=z_i}
 =\delta_{ij}\delta_{\mu\alpha}.
\]
Thus $c_{j,\alpha}=\langle(\Delta^2+\lambda)u,
\chi_j(x)(z_j-x)^\alpha/\alpha!\rangle=0$.
For the case $|\alpha|\le3$ see \cite{Tokmagambetov2026Optimal}.
\end{proof}

\begin{lemma}\label{lem:joint-transverse}
The map $F_0$ is injective on $\mathcal N$.
For $p\in\mathcal N$ and $(\dot p,a)\in T_p\mathcal N\times\R$,
\[
 D\mathscr F(p,0)(\dot p,a)=D_pF_0(p)\dot p-\theta_0a\,dd^*,
 \qquad \ker D\mathscr F(p,0)=\{0\}.
\]
\end{lemma}

\begin{proof}
By \eqref{eq:joint-exactresponse} and Lemma~\ref{lem:joint-jets},
\[
 \rank U=2,\qquad\ran F_0(p)=\ran U=\Span\{w_z,v\},\qquad
 z\ne z'\ \Longrightarrow\ \ran F_0(p)\cap\ran F_0(p')=\{0\}.
\]
Suppose $F_0(p)=F_0(p')$. Then $z'=z$ and
$\mathcal T\partial_{e'}^2G^z=bw_z+cv$ for some $b,c\in\R$.
Comparing coefficients by Lemma~\ref{lem:joint-jets}, we get
\[
 b=0,\qquad e'e'^T=c\,ee^T
 \quad\Longrightarrow\quad 1=|e'|^2=c|e|^2=c,\qquad e'=\pm e .
\]
Thus $U$ is known. By \eqref{eq:joint-exactresponse},
\[
 U^*F_0(p)U=-(U^*U)A^{-1}(U^*U)
 \quad\Longrightarrow\quad
 A=-(U^*U)(U^*F_0(p)U)^{-1}(U^*U).
\]
Hence, by \eqref{fw:eq-Alimit},
\[
 \beta=\frac{\log\lambda}{32\pi}-\frac{A_{12}}2=\beta',\qquad
 \vartheta=A_{22}-\frac3{64}(1-\sqrt\lambda)=\vartheta'.
\]
Thus $p=p'$.

Let $\dot p=(\xi,f,\dot\beta,\dot\vartheta)$, $e\cdot f=0$.
By \eqref{eq:joint-exactresponse} and
$\left.\frac{d}{dt}(A+t\dot A)^{-1}\right|_{t=0}=-A^{-1}\dot A A^{-1}$,
\begin{align*}
 \dot U&=\mathcal T\bigl(-\partial_\xi G^z,\,
          2\partial_e\partial_fG^z-\partial_\xi\partial_e^2G^z\bigr),\\
 \dot F_0&=-\dot U A^{-1}U^*-UA^{-1}\dot U^*+UA^{-1}\dot A A^{-1}U^* .
\end{align*}
Let $Q=I-U(U^*U)^{-1}U^*$. By Lemma~\ref{lem:joint-jets},
$d\notin\ker Q=\ran U$. Since $Q\dot F_0=-Q\dot U A^{-1}U^*$
and $U^*Q=0$, \eqref{eq:joint-remainderder} yields
\begin{equation}\label{eq:joint-normalblock}
 Q\dot F_0Q=0,\qquad
 QD\mathscr F(p,0)(\dot p,a)Q
 =Q(\dot F_0-\theta_0a\,dd^*)Q=-\theta_0a(Qd)(Qd)^* .
\end{equation}
Let $(\dot p,a)\in\ker D\mathscr F(p,0)$. Then
\[
 \theta_0|a|\|Qd\|^2=0
 \quad\Longrightarrow\quad a=0,\quad\dot F_0=0
 \quad\Longrightarrow\quad
 Q\dot U=-Q\dot F_0U(U^*U)^{-1}A=0 .
\]
From the first column we get $\mathcal T\partial_\xi G^z\in\Span\{w_z,v\}$,
so $\xi=0$ by Lemma~\ref{lem:joint-jets}. The second then gives
\[
 ef^T+fe^T=b\,ee^T\quad(b\in\R)
 \quad\Longrightarrow\quad f=(ef^T+fe^T)e=be=0
 \qquad(f\perp e).
\]
Thus $\dot U=0$ and
\[
 0=\dot F_0=(A^{-1}U^*)^*\dot A(A^{-1}U^*)
 \quad\Longrightarrow\quad
 \dot A=\begin{pmatrix}0&-2\dot\beta\\-2\dot\beta&\dot\vartheta\end{pmatrix}=0
 \quad\Longrightarrow\quad \dot p=0 .\qedhere
\]
\end{proof}

\subsection{Finitely many measurements}

We use the following compactness argument
(cf.\ \cite{Alberti2022Finite,Bourgeois2013Lipschitz}).

\begin{lemma}\label{lem:joint-tubular}
Let $\mathcal M$ be a finite-dimensional manifold and
$\mathcal Q\subset\mathcal M$ compact. Suppose that locally, in coordinates $\varphi$, the metric
$d$ satisfies $d(q,q')\asymp|\varphi(q)-\varphi(q')|$. Let $F$ be a $C^1$ map from
a neighbourhood of $\mathcal Q\times\{0\}$ in $\mathcal M\times\R$
into the compact self-adjoint operators on a real separable Hilbert space.
Assume that $F(\cdot,0)$ is injective on $\mathcal Q$ and $DF(q,0)$ is
injective on $T_q\mathcal M\times\R$ for every $q\in\mathcal Q$.

Let $P_m$ project onto the first $m$ vectors of any fixed orthonormal
basis. Set $d_*((q,s),(q',t))=d(q,q')+|s-t|$.
There exist $c,C,s_0>0$ and $m_0\in\mathbb N$ such that
\begin{equation}\label{eq:joint-tubularfinite}
 c\,d_*(a,b)\le\|P_m(F(a)-F(b))P_m\|
 \le\|F(a)-F(b)\|\le C\,d_*(a,b)
\end{equation}
whenever $a,b\in\mathcal Q\times[0,s_0]$ and $m\ge m_0$.
\end{lemma}

\begin{proof}
Suppose the assertion is false. Take $s_0=c=1/n$ and $m_0=C=n$.
For each sufficiently large $n$ there exist $m_n\ge n$ and distinct
$a_n,b_n\in\mathcal Q\times[0,1/n]$ such that, with
$T_n=(F(a_n)-F(b_n))/d_*(a_n,b_n)$,
\[
 \|P_{m_n}T_nP_{m_n}\|<1/n\quad\text{or}\quad\|T_n\|>n .
\]
By compactness we may assume that $a_n\to(q,0)$ and $b_n\to(q',0)$
for some $q,q'\in\mathcal Q$. If $q\ne q'$, injectivity of $F(\cdot,0)$ gives
\[
 d_*(a_n,b_n)\to d(q,q')>0,\qquad
 T_n\to T=\frac{F(q,0)-F(q',0)}{d(q,q')}\ne0 .
\]
If $q=q'$, take local coordinates in a ball about $(q,0)$.
Then $v_n=(a_n-b_n)/d_*(a_n,b_n)$ satisfies $|v_n|\asymp1$.
Passing to a subsequence and using the injectivity of $DF(q,0)$, we get
\[
 v_n\to v\ne0,\qquad
 T_n=\int_0^1DF\bigl(b_n+t(a_n-b_n)\bigr)v_n\,dt
 \longrightarrow T=DF(q,0)v\ne0 .
\]
In both cases $T$ is compact and self-adjoint. Since $P_{m_n}\to I$ strongly,
\[
 \|P_{m_n}T_nP_{m_n}-T\|
 \le\|T_n-T\|+2\|(I-P_{m_n})T\|\to0 .
\]
Thus $1/n<\|T\|/2\le\|P_{m_n}T_nP_{m_n}\|\le\|T_n\|\le2\|T\|<n$
for all large $n$, a contradiction.
\end{proof}

\begin{theorem}[Joint recovery]\label{thm:joint-recovery}
Let $\gamma,\mathcal P,\lambda$ be as in Section~\ref{sec:joint}.1.
For any orthonormal basis $(\psi_j)$ of $\Y$ define
$P_m=\sum_{j=1}^m\psi_j\psi_j^*$ and
$F_m(p,s)=P_m\mathscr F(p,s)P_m$.
There exist $m\ge3$, $0<s_0\le1$ and $c,C>0$ such that
\begin{equation}\label{eq:joint-bilip}
 \begin{aligned}
 c\bigl(d_{\mathcal P}(p,p')+|s-t|\bigr)
 &\le\|F_m(p,s)-F_m(p',t)\|\\
 &\le\|\mathscr F(p,s)-\mathscr F(p',t)\|\\
 &\le C\bigl(d_{\mathcal P}(p,p')+|s-t|\bigr)
 \end{aligned}
\end{equation}
for all $(p,s),(p',t)\in\mathcal P\times[0,s_0]$. Moreover, $m$ can
be chosen so that
\begin{equation}\label{eq:joint-compressedjets}
 \inf_{\substack{p\in\mathcal P\\y\in\R^3,\ |y|=1}}
 \|P_m(w_z,v,d)y\|_{\Y}>0 .
\end{equation}
In particular, $(p,s)$ depends Lipschitz continuously on the
$m(m+1)/2$ readings
$\langle\psi_i,\mathscr F(p,s)\psi_j\rangle$, $1\le i\le j\le m$.
\end{theorem}

\begin{proof}
Lemmas~\ref{lem:joint-compactification} and~\ref{lem:joint-transverse}
allow us to apply Lemma~\ref{lem:joint-tubular} with $F=\mathscr F$ and
$\mathcal Q=\mathcal P$. This gives \eqref{eq:joint-bilip}.

By Lemma~\ref{lem:joint-jets} the compact set
\[
 \{(w_z,v,d)y:z\in K,\ e\in\Sph,\ y\in\R^3,\ |y|=1\}
\]
does not contain zero. Since $P_m\to I$ uniformly on this set,
\eqref{eq:joint-compressedjets} holds for all large $m$.
The last assertion follows from $F_m=F_m^*$.
\end{proof}

\section{Resolution of the spacing}\label{sec:resolution}

Regard $F_m$ as a matrix in $\mathcal D_m=\operatorname{Sym}_m(\R)$
with the operator norm. We may assume $Y=Y^T$, since for $T\in\mathcal D_m$,
\[
 \left\|\frac{Y+Y^T}2-T\right\|
 \le\tfrac12\bigl(\|Y-T\|+\|(Y-T)^T\|\bigr)=\|Y-T\| .
\]
Throughout this section $c,C$ are the constants in \eqref{eq:joint-bilip}.

\subsection{Reconstruction by residual minimization}

\begin{theorem}\label{thm:resolution-upper}
Let $(p,s)\in\mathcal P\times(0,s_0]$ and $\|Y-F_m(p,s)\|\le\delta$.
If
\[
 (\widehat p,\widehat s)\in
 \underset{(p',t)\in\mathcal P\times[0,s_0]}{\arg\min}
 \,\|Y-F_m(p',t)\| ,
\]
then
\begin{equation}\label{eq:resolution-joint-error}
 c\bigl(d_{\mathcal P}(\widehat p,p)+|\widehat s-s|\bigr)
 \le\|F_m(\widehat p,\widehat s)-F_m(p,s)\|\le2\delta .
\end{equation}
Suppose $4\delta\le cs$. Then $\widehat s\ge s/2$. For $h=e^{-1/s}$ and
$\widehat h=e^{-1/\widehat s}$,
\begin{equation}\label{eq:resolution-log-error}
 \left|\log\frac{\widehat h}h\right|
 =\frac{|\widehat s-s|}{s\widehat s}\le\frac{4\delta}{cs^2},\qquad
 \left|\frac{\widehat h}h-1\right|\le e^{4\delta/(cs^2)}-1 .
\end{equation}
If $8\delta\le cs^2$, then
\begin{equation}\label{eq:resolution-relative-upper}
 \left|\frac{\widehat h}h-1\right|
 \le\frac{8\delta}{cs^2}=\frac8c\,\delta\Lh^2 .
\end{equation}
\end{theorem}

\begin{proof}
A minimizer exists by compactness. Since
\[
 \|F_m(\widehat p,\widehat s)-F_m(p,s)\|
 \le\|Y-F_m(\widehat p,\widehat s)\|+\|Y-F_m(p,s)\|
 \le2\|Y-F_m(p,s)\|\le2\delta ,
\]
\eqref{eq:joint-bilip} gives \eqref{eq:resolution-joint-error}.
If $4\delta\le cs$, then
\[
 \widehat s\ge s-|\widehat s-s|\ge s-\frac{2\delta}c\ge\frac s2,
 \qquad
 \left|\log\frac{\widehat h}h\right|
 =\frac{|\widehat s-s|}{s\widehat s}
 \le\frac{4\delta}{cs^2}.
\]
Thus $|\widehat h/h-1|\le e^{4\delta/(cs^2)}-1$.
If $8\delta\le cs^2$, then $4\delta\le cs$ since $s\le1$, and
\[
 e^{4\delta/(cs^2)}-1=\int_0^{4\delta/(cs^2)}e^t\,dt
 \le e^{1/2}\frac{4\delta}{cs^2}\le\frac{8\delta}{cs^2}.\qedhere
\]
\end{proof}

\subsection{Minimax relative error}

Fix $a>0$ and put $L_*=\log(1/h_*)$ for $h_*>0$. We assume that
\begin{equation}\label{eq:window}
 L_*\ge\max\{2a,a+1/s_0\},\qquad
 h\in I_*:=\{r>0:|\log(r/h_*)|\le a\}=[e^{-a}h_*,e^ah_*].
\end{equation}
Then $h\in I_*$ implies $|\Lh-L_*|\le a$, $L_*/2\le\Lh\le3L_*/2$
and $1/\Lh\le s_0$. Define
\begin{equation}\label{eq:resolution-risk}
 \mathfrak R_{\rm pt}(\eta;h_*)=
 \inf_{\widehat h:\mathcal D_m\to I_*}
 \sup_{\substack{p\in\mathcal P,\,h\in I_*\\
 Y\in\mathcal D_m,\,\|Y-F_m(p,1/\Lh)\|\le\eta}}
 \left|\frac{\widehat h(Y)}h-1\right|.
\end{equation}
It suffices to take $\widehat h(Y)\in I_*$ since
$|\operatorname{proj}_{I_*}x-h|\le|x-h|$ for $h\in I_*$.
For full data, $\mathfrak R_\infty$ is given by \eqref{eq:resolution-risk}
with $F_m$ replaced by $\mathscr F$ and $\mathcal D_m$ by
$\{Y\in\mathcal L(\Y):Y=Y^*\}$.

\begin{theorem}\label{thm:resolution-minimax}
Assume \eqref{eq:window}. For all $\eta\ge0$,
\begin{equation}\label{eq:resolution-minimax}
 c_a\min\{1,\eta L_*^2\}
 \le\mathfrak R_\infty(\eta;h_*)
 \le\mathfrak R_{\rm pt}(\eta;h_*)
 \le C_a\min\{1,\eta L_*^2\},
\end{equation}
where $c_a=\tanh(a/2)\min\{1,1/(4aC)\}$ and
$C_a=e^{2a}\max\{2a,9/(2c)\}$.
The lower bound holds for each fixed $p\in\mathcal P$.
\end{theorem}

\begin{proof}
Let $\widehat h:\mathcal D_m\to I_*$. Since
\[
 \|P_mYP_m-F_m(p,s)\|=\|P_m(Y-\mathscr F(p,s))P_m\|
 \le\|Y-\mathscr F(p,s)\|,
\]
the estimator $Y\mapsto\widehat h(P_mYP_m)$ gives
$\mathfrak R_\infty(\eta;h_*)\le\mathfrak R_{\rm pt}(\eta;h_*)$
by \eqref{eq:resolution-risk}.

For each admissible $Y\in\mathcal D_m$, compactness gives
$(\widehat p,\widehat h)\in\mathcal P\times I_*$ with
\[
 \|Y-F_m(\widehat p,1/L_{\widehat h})\|
 =\min_{p'\in\mathcal P,\,h'\in I_*}\|Y-F_m(p',1/L_{h'})\|
 \le\|Y-F_m(p,1/\Lh)\|\le\eta .
\]
By \eqref{eq:joint-bilip} and \eqref{eq:window},
\begin{align*}
 c\left|\frac1{L_{\widehat h}}-\frac1{\Lh}\right|
 &\le\|F_m(\widehat p,1/L_{\widehat h})-F_m(p,1/\Lh)\|\le2\eta,\\
 |L_{\widehat h}-\Lh|
 &\le\min\left\{2a,\frac{2\eta}c L_{\widehat h}\Lh\right\}
 \le\min\left\{2a,\frac{2\eta}c\left(\frac{3L_*}2\right)^2\right\}
 =\min\{2a,9\eta L_*^2/(2c)\}.
\end{align*}
Hence
\[
 \left|\frac{\widehat h}h-1\right|
 =\left|\int_0^{\Lh-L_{\widehat h}} e^t\,dt\right|
 \le e^{2a}|\Lh-L_{\widehat h}|
 \le e^{2a}\min\{2a,9\eta L_*^2/(2c)\}.
\]

For the lower bound fix $p$ and put
\[
 t=\min\{a,\eta L_*^2/(4C)\},\qquad h_1=h_*,\quad h_2=e^th_*,
 \qquad Y_i=\mathscr F(p,1/L_{h_i}) .
\]
Then $h_i\in I_*$. For $Y=(Y_1+Y_2)/2$, \eqref{eq:joint-bilip} and $t\le L_*/2$ give
\[
 \max_{i=1,2}\|Y-Y_i\|=\tfrac12\|Y_1-Y_2\|
 \le\frac C2\left(\frac1{L_*-t}-\frac1{L_*}\right)
 \le\frac{Ct}{L_*^2}\le\frac\eta4 .
\]
For $x=\widehat h(Y)$ we have
\begin{equation}\label{eq:resolution-relative-two-point}
 \max_{i=1,2}\frac{|x-h_i|}{h_i}
 \ge\frac{|x-h_1|+|x-h_2|}{h_1+h_2}
 \ge\frac{h_2-h_1}{h_2+h_1}
 =\frac{e^t-1}{e^t+1}=\tanh(t/2).
\end{equation}
Since $\tanh$ is concave on $[0,\infty)$ and $0\le t\le a$,
\[
 \tanh(t/2)\ge\frac ta\tanh(a/2)
 =\tanh(a/2)\min\{1,\eta L_*^2/(4aC)\}
 \ge c_a\min\{1,\eta L_*^2\},
\]
where $c_a=\tanh(a/2)\min\{1,1/(4aC)\}$.
\end{proof}

By \eqref{eq:resolution-minimax}, as $h_*\downarrow0$,
\[
 \mathfrak R_\infty(\eta;h_*)\to0
 \quad\Longleftrightarrow\quad \mathfrak R_{\rm pt}(\eta;h_*)\to0
 \quad\Longleftrightarrow\quad \eta L_*^2\to0 .
\]

\subsection{Detecting the third singular value}

Write $\sigma_1(T)\ge\cdots\ge\sigma_m(T)$ for the singular values of
$T\in\mathcal D_m$. Let $d_m=P_md$ and let $Q_m$ project orthogonally
onto $(\ran P_mU)^\perp$ in $P_m\Y$. By \eqref{eq:joint-compressedjets},
\[
 \kappa_m(p)=\theta_0\|Q_md_m\|^2,\qquad
 \inf_{p\in\mathcal P}\kappa_m(p)>0 .
\]

\begin{theorem}\label{thm:resolution-detection}
For small $s>0$, $F_m(p,s)$ has rank three and
\begin{equation}\label{eq:resolution-third-singular}
 \begin{aligned}
 \sigma_3(F_m(p,s))&=\kappa_m(p)s+O(s^2),\\
 \|F_m(p,s)-F_m(p,0)\|&=\theta_0\|d_m\|^2s+O(s^2)
 \end{aligned}
\end{equation}
uniformly for $p\in\mathcal P$. Let $T=F_m(p,0)\in\mathcal A\subset\{S\in\mathcal D_m:\rank S\le2\}$.
Then $\dist(F_m(p,s),\mathcal A)\asymp s$.
If $2\eta<\sigma_3(F_m(p,s))$, then
\begin{align*}
 \dist(Y,\mathcal A)\le\eta
 &\quad\Longrightarrow\quad \sigma_3(Y)\le\eta,\\
 \|Y-F_m(p,s)\|\le\eta
 &\quad\Longrightarrow\quad \sigma_3(Y)\ge\sigma_3(F_m(p,s))-\eta>\eta .
\end{align*}
If $\|F_m(p,s)-T\|\le2\eta$, then $Y=(F_m(p,s)+T)/2$ satisfies
$\|Y-F_m(p,s)\|=\|Y-T\|\le\eta$.
\end{theorem}

\begin{proof}
Set $r=Q_md_m$ and $T_s=T-\theta_0s\,d_md_m^*$. By
\eqref{eq:joint-exactresponse} and \eqref{eq:joint-compressedjets},
\[
 \ran T=\ran(P_mU),\qquad \rank T=2,\qquad
 0\ne r\perp\ran T,\qquad \rank F_m(p,s)\le3 .
\]
Put $w=d_m-r\in\ran T$. Choose an orthonormal basis of
$\ran T\oplus\R r$ with last vector $r/\|r\|$.
Since $Tr=0$ and $d_m^*r=\|r\|^2$,
\[
 \bigl(T_s|_{\ran T\oplus\R r}\bigr)
 \begin{pmatrix}I&0\\-w^*/\|r\|&1\end{pmatrix}
 =
 \begin{pmatrix}
 T|_{\ran T}&-\theta_0s\|r\|w\\
 0&-\theta_0s\|r\|^2
 \end{pmatrix}.
\]
The second factor on the left has determinant $1$. Hence
\[
 \det\bigl(T_s|_{\ran T\oplus\R r}\bigr)
 =-\theta_0s\|r\|^2\det\bigl(T|_{\ran T}\bigr).
\]
As $T_s=0$ on $(\ran T\oplus\R r)^\perp$,
\[
 \prod_{j=1}^3\sigma_j(T_s)
 =\left|\det\bigl(T_s|_{\ran T\oplus\R r}\bigr)\right|
 =\theta_0s\|r\|^2\sigma_1(T)\sigma_2(T).
\]
Compactness gives $\min_{p\in\mathcal P}\sigma_2(T)>0$.
By the singular value inequality \cite{Bhatia1997Matrix},
\[
 \max_{j=1,2}|\sigma_j(T_s)-\sigma_j(T)|
 \le\|T_s-T\|=\theta_0s\|d_m\|^2=O(s).
\]
Thus, uniformly in $p$,
\[
 \sigma_3(T_s)=\theta_0s\|r\|^2
 \frac{\sigma_1(T)\sigma_2(T)}{\sigma_1(T_s)\sigma_2(T_s)}
 =\theta_0s\|r\|^2(1+O(s))=\kappa_m(p)s+O(s^2).
\]
By \eqref{eq:joint-remainderder},
\[
 \max\left\{|\sigma_3(F_m(p,s))-\sigma_3(T_s)|,\,
 \bigl|\|F_m(p,s)-T\|-\theta_0s\|d_m\|^2\bigr|\right\}
 \le\|F_m(p,s)-T_s\|=O(s^2).
\]
This proves \eqref{eq:resolution-third-singular}.
Since $\sigma_3(S)=0$ for $S\in\mathcal A$ and $T\in\mathcal A$,
\[
 \sigma_3(F_m(p,s))
 \le\inf_{S\in\mathcal A}\|F_m(p,s)-S\|
 =\dist(F_m(p,s),\mathcal A)\le\|F_m(p,s)-T\| .
\]
For observations within $\eta$ of a member of $\mathcal A$ we have
$\sigma_3(Y)\le\eta$. For the triplet,
$\sigma_3(Y)\ge\sigma_3(F_m(p,s))-\eta$.
If $\|F_m(p,s)-T\|\le2\eta$, the midpoint of these two matrices
is admissible for both models.
\end{proof}

\subsection{Effect of the approximation error}

Let $F_m^{\rm sm}(p,h)$ be the compressed response of the smooth
potential in Section~\ref{sm:sec-smoothing}. Suppose that
\begin{equation}\label{eq:resolution-smooth-hypothesis}
 \|F_m^{\rm sm}(p,h)-F_m(p,1/\Lh)\|\le E(p,h),\qquad
 E_*=\sup_{p\in\mathcal P,\,h\in I_*}E(p,h)<\infty .
\end{equation}
Define $\mathfrak R_{\rm sm}$ by replacing $F_m(p,1/\Lh)$ in
\eqref{eq:resolution-risk} by $F_m^{\rm sm}(p,h)$.

\begin{corollary}\label{cor:resolution-smooth}
Assume \eqref{eq:resolution-smooth-hypothesis}. If $\|Y-F_m^{\rm sm}(p,h)\|\le\eta$, then
Theorem~\ref{thm:resolution-upper} applies with $\delta=\eta+E(p,h)$.
Under \eqref{eq:window},
\begin{align}
 \mathfrak R_{\rm sm}(\eta;h_*)&\le C_a\min\{1,(\eta+E_*)L_*^2\}
 \qquad(\eta\ge0),\label{eq:resolution-smooth-upper}\\
 \mathfrak R_{\rm sm}(\eta;h_*)&\asymp\min\{1,\eta L_*^2\}
 \qquad(\eta\ge2E_*).\label{eq:resolution-smooth-sharp}
\end{align}
For $\varepsilon=h^q$ with fixed $q>2$, one may take
\begin{equation}\label{eq:resolution-smooth-width}
 E_*\le C_{a,q}\bigl(h_*^q\sqrt{L_*}+h_*^{2q-4}L_*\bigr)
 =o(L_*^{-2}).
\end{equation}
\end{corollary}

\begin{proof}
By \eqref{eq:resolution-smooth-hypothesis},
\[
 \bigl|\|Y-F_m^{\rm sm}(p,h)\|-\|Y-F_m(p,1/\Lh)\|\bigr|
 \le E(p,h)\le E_* .
\]
Hence Theorem~\ref{thm:resolution-upper} applies with $\delta=\eta+E(p,h)$.
By \eqref{eq:resolution-risk} and Theorem~\ref{thm:resolution-minimax},
\begin{align*}
 \mathfrak R_{\rm sm}(\eta;h_*)&\le\mathfrak R_{\rm pt}(\eta+E_*;h_*)
 \le C_a\min\{1,(\eta+E_*)L_*^2\} &&(\eta\ge0),\\
 \mathfrak R_{\rm sm}(\eta;h_*)&\ge\mathfrak R_{\rm pt}(\eta-E_*;h_*)
 \ge c_a\min\{1,(\eta-E_*)L_*^2\} &&(\eta\ge E_*).
\end{align*}
For $\eta\ge2E_*$ we have $\eta/2\le\eta-E_*\le\eta+E_*\le3\eta/2$, so
\[
 \tfrac12 c_a\min\{1,\eta L_*^2\}
 \le\mathfrak R_{\rm sm}(\eta;h_*)
 \le\tfrac32 C_a\min\{1,\eta L_*^2\}.
\]
For $\varepsilon=h^q$ take $E(p,h)=C\mathfrak e(h,h^q)$ by
Corollary~\ref{sm:cor-response}. Since
$e^{-a}\le h/h_*\le e^a$ and $1/2\le\Lh/L_*\le3/2$ on $I_*$,
\[
 E_*=C\sup_{h\in I_*}\bigl(h^q\sqrt{\Lh}+h^{2q-4}(1+q\Lh)\bigr)
 \le C_{a,q}\bigl(h_*^q\sqrt{L_*}+h_*^{2q-4}L_*\bigr)
 =o(L_*^{-2}).\qedhere
\]
\end{proof}

\section{Smooth potentials and exterior observations}\label{sm:sec-smoothing}

Let $\rho\in C_c^\infty(\R^2)$ satisfy $\rho\ge0$,
$\int_{\R^2}\rho(x)\,dx=1$ and $\supp\rho\subset\overline{B(0,1)}$. We require neither
$\rho(x)=\rho(-x)$ nor $\int x\rho(x)\,dx=0$. Put
$\rho_\varepsilon(x)=\varepsilon^{-2}\rho(x/\varepsilon)$.
With $b_o,b_c$ as in \eqref{fw:eq-strengths}, set
\begin{equation}\label{sm:eq-potential}
 \begin{aligned}
 W_{h,\varepsilon}&=\sum_{j\in\{-,0,+\}}\alpha_j\rho_\varepsilon(\cdot-x_j),
 &(\alpha_-,\alpha_0,\alpha_+)&=(b_o^{-1},b_c^{-1},b_o^{-1}),\\
 \widetilde H_{h,\varepsilon}&=\Delta^2+W_{h,\varepsilon},
 &\widetilde q_{h,\varepsilon}[u]&=\|\Delta u\|_2^2+
                          \int_{\R^2}W_{h,\varepsilon}|u|^2 .
 \end{aligned}
\end{equation}
Since $W_{h,\varepsilon}\in C_c^\infty(\R^2)$,
$\Dom\widetilde q_{h,\varepsilon}=H^2(\R^2)$. Throughout,
$0<h<e^{-1}$ and $\lambda=\Lambda+1$, with $\Lambda$ as in
\eqref{eq:joint-shift}.

For sharp conditions on $\varepsilon=o(h)$ preserving the limit
and the first correction see \cite{Tokmagambetov2026Scalar}.
We estimate the error for $\varepsilon=h^q$, $q>2$, by the same
method of averaged evaluations.

\begin{theorem}\label{sm:thm-smooth}
Let $q>2$, $\varepsilon=h^q$ and $L_\varepsilon=\log(1/\varepsilon)=q\Lh$.
For some $C,h_0>0$ depending only on $\rho,q,\mathcal K,\Lambda$,
we have $\widetilde H_{h,\varepsilon}\ge-\Lambda$ and
\begin{equation}\label{sm:eq-resolvent-error}
 \|(\widetilde H_{h,\varepsilon}+\lambda)^{-1}-(H_h+\lambda)^{-1}\|
 \le C\mathfrak e(h,\varepsilon),\qquad
 \mathfrak e(h,\varepsilon)=\varepsilon\sqrt{\Lh}
       +\frac{\varepsilon^2}{h^4}(1+L_\varepsilon)
\end{equation}
whenever $0<h<h_0$ and $(z,e,\beta,\vartheta)\in\R^2\times\Sph\times\mathcal K$.
In particular, for each $N>0$,
\begin{equation}\label{sm:eq-superlog}
 \Lh^N\mathfrak e(h,h^q)
 =h^q\Lh^{N+1/2}+h^{2(q-2)}\Lh^N(1+q\Lh)
 \longrightarrow0\qquad(h\downarrow0).
\end{equation}
Hence \eqref{fw:eq-limit-resolvent} and \eqref{fw:eq-sharp-norm}
hold with $H_h$ replaced by $\widetilde H_{h,h^q}$.
\end{theorem}

\begin{proof}
\emph{Averaged evaluations.}
We compare $\widetilde H=\widetilde H_{h,\varepsilon}$ with the
operator $\overline H$ of the form
\[
 \overline q[u]=\|\Delta u\|_2^2+\sum_j\alpha_j|\ell_j(u)|^2,\qquad
 \ell_j(u)=\int_{\R^2}\rho_\varepsilon(x-x_j)u(x)\,dx,\quad u\in H^2(\R^2).
\]
The perturbation of $\Delta^2$ is bounded and has rank at most three.
Write $\widetilde q=\widetilde q_{h,\varepsilon}$ and
$P_\varepsilon f=\rho_\varepsilon*f$. For $\mu>0$ we have
\[
 \ell_j(u)=a_{0,\mu}(P_\varepsilon G_\mu^{x_j},u),\qquad
 a_{0,\mu}(P_\varepsilon G_\mu^{x_i},P_\varepsilon G_\mu^{x_j})
 =M_{\mu,\varepsilon}(x_i-x_j),
\]
where $a_{0,\mu}(\cdot,\cdot)$ is the sesquilinear form of
\eqref{fw:eq-trace} and
\[
 M_{\mu,\varepsilon}(x)=
 \frac1{(2\pi)^2}\int_{\R^2}
 \frac{e^{ix\cdot\xi}|\widehat\rho(\varepsilon\xi)|^2}{|\xi|^4+\mu}\,d\xi .
\]
This kernel is real and even for every real $\rho$. Since
\begin{align*}
 1-|\widehat\rho(\varepsilon\xi)|^2
 &=\iint\rho(s)\rho(t)\bigl[1-\cos(\varepsilon\xi\cdot(s-t))\bigr]\,ds\,dt\\
 &\le C\min\{\varepsilon^2|\xi|^2,1\},
\end{align*}
we have
\begin{equation}\label{sm:eq-gram-error}
 \|M_{\mu,\varepsilon}-G_\mu\|_\infty
 \le C\left(\varepsilon^2\int_0^{1/\varepsilon}\frac{r^3\,dr}{1+r^4}
       +\int_{1/\varepsilon}^\infty\frac{r\,dr}{1+r^4}\right)
 \le C\varepsilon^2(1+L_\varepsilon) .
\end{equation}
For $0<|y|<1/2$, the same integral estimate gives
\begin{equation}\label{sm:eq-modulus}
 |u(x+y)-u(x)|^2
 \le C\|u\|_{H^2}^2\int_{\R^2}\frac{|e^{i\xi\cdot y}-1|^2}{1+|\xi|^4}\,d\xi
 \le C|y|^2(1+|\log|y||)\|u\|_{H^2}^2 .
\end{equation}
Consequently,
\begin{equation}\label{sm:eq-variance}
\begin{aligned}
 &\int\rho_\varepsilon(x-x_j)|u(x)|^2\,dx-|\ell_j(u)|^2\\
 &\quad=\tfrac12\iint\rho(s)\rho(t)
 |u(x_j+\varepsilon s)-u(x_j+\varepsilon t)|^2\,ds\,dt
 \le C\varepsilon^2(1+L_\varepsilon)\|u\|_{H^2}^2 ,
\end{aligned}
\end{equation}
since $r^2|\log r|$ is bounded on $(0,2]$.

\emph{A common lower bound.}
Let $\overline K_{h,\mu}$ be the matrix in \eqref{fw:eq-blocks} with
$M_\mu$ replaced by $(M_{\mu,\varepsilon}(x_i-x_j))_{i,j}$.
We keep $B=\diag(b_o,b_c,b_o)$. From \eqref{fw:eq-C} we get
\[
 C_h^{-1}=
 \begin{pmatrix}
 0&-1/(2h)&1/h^2\\
 1&0&-2/h^2\\
 0&1/(2h)&1/h^2
 \end{pmatrix},\qquad
 \|C_h^{-1}\|^2\le 1+\frac1{2h^2}+\frac6{h^4}\le\frac8{h^4}.
\]
Thus, by \eqref{sm:eq-gram-error}, for $\mu\in\{\Lambda,\lambda\}$,
\begin{equation}\label{sm:eq-transformed-error}
 \|\overline K_{h,\mu}-K_{h,\mu}\|
 \le3\|C_h^{-1}\|^2\|M_{\mu,\varepsilon}-G_\mu\|_\infty
 \le Ch^{2q-4}(1+q\Lh)=o(1).
\end{equation}
Since $M_{\mu,\varepsilon}(-x)=M_{\mu,\varepsilon}(x)$,
$\overline K_{h,\mu}$ has the form \eqref{fw:eq-blocks}.
By Lemma~\ref{fw:lem-blocks} and \eqref{sm:eq-transformed-error},
\[
 \overline A_{h,\mu}=A_\mu+o(1),\qquad
 \overline k_{h,\mu}=3c_0\Lh+\kappa_\mu(\beta)+o(1).
\]
Write $m_r=M_{\Lambda,\varepsilon}(re)$. The outer block has eigenvalues
$b_o+m_0\pm m_{2h}\ge b_o>0$, since
\[
 m_0\pm m_{2h}=\frac1{(2\pi)^2}\int_{\R^2}
 \frac{(1\pm\cos(2h\xi_e))|\widehat\rho(\varepsilon\xi)|^2}
 {|\xi|^4+\Lambda}\,d\xi\ge0 .
\]
By \eqref{sm:eq-gram-error}, $m_0,m_{2h}\to g_\Lambda$.
Hence, as in \eqref{fw:eq-schur}, the Schur complement satisfies
\[
 \overline S_h=b_c+m_0-\frac{2m_h^2}{b_o+m_0+m_{2h}},\qquad
 \frac{\overline S_h}{h^4}
 =\frac{\det\overline A_{h,\Lambda}}{2(b_o+m_0+m_{2h})}
 \longrightarrow\frac{\det A_\Lambda}{4g_\Lambda}<0 .
\]
As in the proof of Theorem~\ref{fw:thm-forward}(i), with $\ell_j$
in place of evaluation at $x_j$,
\begin{equation}\label{sm:eq-averaged-coercivity}
 \overline q[u]+\Lambda\|u\|_2^2
 \ge\frac{-\overline S_h}{|b_c|}
 \left(a_{0,\Lambda}[u]+\frac{|\ell_-(u)|^2+|\ell_+(u)|^2}{b_o}\right)
 \ge c\,\frac{h^2}{\Lh}\|u\|_{H^2}^2 .
\end{equation}
By \eqref{fw:eq-signs}, $\sum_j|\alpha_j|\le C/(h^2\Lh)$.
Thus \eqref{sm:eq-variance} and \eqref{sm:eq-averaged-coercivity} give
\begin{equation}\label{sm:eq-relative-error}
 \begin{aligned}
 |\widetilde q[u]-\overline q[u]|
 &\le C\frac{\varepsilon^2(1+L_\varepsilon)}{h^2\Lh}\|u\|_{H^2}^2\\
 &\le\delta_h\bigl(\overline q[u]+\Lambda\|u\|_2^2\bigr),\qquad
 \delta_h=C'\frac{\varepsilon^2(1+L_\varepsilon)}{h^4}
 =C'h^{2q-4}(1+q\Lh)=o(1).
 \end{aligned}
\end{equation}
Take $h$ so small that $\delta_h\le1/2$. By
\eqref{sm:eq-averaged-coercivity} and \eqref{sm:eq-relative-error},
\[
 0\le(1-\delta_h)(\overline H+\Lambda)
 \le\widetilde H+\Lambda\le(1+\delta_h)(\overline H+\Lambda).
\]

\emph{Resolvent comparison.}
Set $B_0=\overline H+\lambda$. As $\lambda=\Lambda+1$, we have $B_0\ge I$ and
\[
 (1-\delta_h)B_0
 \le(1-\delta_h)B_0+\delta_h I\le\widetilde H+\lambda
 \le(1+\delta_h)B_0-\delta_h I\le(1+\delta_h)B_0 .
\]
Taking inverses and subtracting $B_0^{-1}$, we obtain
\[
 -\frac{\delta_h}{1+\delta_h}B_0^{-1}
 \le(\widetilde H+\lambda)^{-1}-B_0^{-1}
 \le\frac{\delta_h}{1-\delta_h}B_0^{-1}.
\]
Since $\delta_h\le1/2$,
\[
 \|(\widetilde H+\lambda)^{-1}-B_0^{-1}\|
 \le\frac{\delta_h}{1-\delta_h}\|B_0^{-1}\|
 \le\frac{\delta_h}{1-\delta_h}\le2\delta_h .
\]

We drop the subscript $\lambda$ from $V_h,K_h,\overline K_h$.
By \eqref{fw:eq-site-resolvent} and \eqref{fw:eq-blocks},
\[
 \begin{aligned}
 B_0^{-1}-(H_h+\lambda)^{-1}
 &=V_hK_h^{-1}V_h^*-(P_\varepsilon V_h)\overline K_h^{-1}(P_\varepsilon V_h)^*\\
 &=V_h(K_h^{-1}-\overline K_h^{-1})V_h^*
   +(I-P_\varepsilon)V_h\overline K_h^{-1}V_h^*\\
 &\quad+P_\varepsilon V_h\overline K_h^{-1}\bigl((I-P_\varepsilon)V_h\bigr)^* .
 \end{aligned}
\]
The block estimates and \eqref{sm:eq-transformed-error} yield
\begin{align*}
 \|K_h^{-1}\|+\|\overline K_h^{-1}\|&\le C,\\
 \|K_h^{-1}-\overline K_h^{-1}\|
 &=\|K_h^{-1}(\overline K_h-K_h)\overline K_h^{-1}\|
 \le C^2\|\overline K_h-K_h\|\le C'\delta_h .
\end{align*}
Finally, $|\widehat\rho(\varepsilon\xi)|\le\|\rho\|_1=1$ and
\[
 |1-\widehat\rho(\varepsilon\xi)|
 \le\int_{|y|\le1}2\left|\sin\frac{\varepsilon y\cdot\xi}{2}\right|\rho(y)\,dy
 \le\varepsilon|\xi|\int_{|y|\le1}|y|\rho(y)\,dy\le\varepsilon|\xi|.
\]
For $f\in H^1(\R^2)$, Plancherel's theorem gives
\[
 \|P_\varepsilon f\|_2\le\|f\|_2,\qquad
 \|(I-P_\varepsilon)f\|_2^2
 \le\frac{\varepsilon^2}{(2\pi)^2}
 \int_{\R^2}|\xi|^2|\widehat f(\xi)|^2\,d\xi
 =\varepsilon^2\|\nabla f\|_2^2 .
\]
By \eqref{fw:eq-C} and \eqref{fw:eq-diff}--\eqref{fw:eq-H1},
\[
 \|P_\varepsilon V_h\|\le\|V_h\|\le C,\qquad
 \|(I-P_\varepsilon)V_h\|\le\varepsilon\|V_h\|_{\C^3\to H^1}
 \le C\varepsilon\sqrt{\Lh}.
\]
Consequently,
\begin{align*}
 \|(\widetilde H+\lambda)^{-1}-(H_h+\lambda)^{-1}\|
 &\le2\delta_h+\|V_h\|^2\|K_h^{-1}-\overline K_h^{-1}\|\\
 &\quad+2\|V_h\|\,\|\overline K_h^{-1}\|\,\|(I-P_\varepsilon)V_h\|\\
 &\le C(\delta_h+\varepsilon\sqrt{\Lh})\le C'\mathfrak e(h,\varepsilon).
\end{align*}
Since $q>2$, for $N>0$,
\[
 \Lh^N\mathfrak e(h,h^q)
 =e^{-q\Lh}\Lh^{N+1/2}+e^{-2(q-2)\Lh}\Lh^N(1+q\Lh)
 \longrightarrow0 .\qedhere
\]
\end{proof}

\subsection{Exterior observations}\label{sm:sec-transfer}

Let $\Gamma\subset\R^2$ be a smooth simple closed curve enclosing a
fixed compact set $K_{\rm src}$ such that
$\{x_-,x_0,x_+\}\cup\supp W_{h,\varepsilon}\subset K_{\rm src}$.
Choose an open collar $\mathcal O$ of $\Gamma$ with
$\mathcal O\cap K_{\rm src}=\varnothing$. On an open arc $\gamma\subset\Gamma$
define $\mathcal T$ and $\Y$ as in Section~\ref{sec:joint}.

\begin{lemma}\label{sm:lem-trace}
Fix $\lambda>0$ and a collar $\mathcal O'\Subset\mathcal O$ of $\Gamma$.
Then
\[
 \mathcal Z=\{v\in L^2(\mathcal O;\R):
             (\Delta^2+\lambda)v=0\text{ in }\mathcal D'(\mathcal O)\}
\]
is a closed subspace of $L^2(\mathcal O;\R)$. Moreover, for $k\ge0$ and $v\in\mathcal Z$,
\begin{equation}\label{sm:eq-collar}
 \|v\|_{H^k(\mathcal O')}\le C_k\|v\|_{L^2(\mathcal O)},\qquad
 \|\mathcal Tv\|_\Y\le C_{\mathcal O,\lambda}\|v\|_{L^2(\mathcal O)} .
\end{equation}
\end{lemma}

\begin{proof}
In $L^2(\mathcal O;\R)$ we have
$\mathcal Z=((\Delta^2+\lambda)C_c^\infty(\mathcal O;\R))^\perp$.
Hence $\mathcal Z$ is closed. For $\chi,\psi\in C_c^\infty(\mathcal O)$
with $\psi=1$ near $\supp\chi$ and $v\in\mathcal Z$,
\begin{align*}
 [\Delta,\chi]&=2\nabla\chi\cdot\nabla+(\Delta\chi),\\
 (\Delta^2+\lambda)(\chi v)
 &=[\Delta^2,\chi](\psi v)
 =\bigl(\Delta[\Delta,\chi]+[\Delta,\chi]\Delta\bigr)(\psi v).
\end{align*}
Thus for $j\ge0$,
\[
 \|\chi v\|_{H^{j+1}}
 =\|R_0(\lambda)[\Delta^2,\chi](\psi v)\|_{H^{j+1}}
 \le C\|[\Delta^2,\chi](\psi v)\|_{H^{j-3}}
 \le C'\|\psi v\|_{H^j}.
\]
Choose $\chi=1$ near $\overline{\mathcal O'}$. Iteration with nested
cutoffs and the trace theorem \cite{Gazzola2010Polyharmonic} give
\begin{align*}
 \|v\|_{H^k(\mathcal O')}&\le\|\chi v\|_{H^{\lceil k\rceil}(\R^2)}
 \le C_k\|v\|_{L^2(\mathcal O)},\\
 \|\mathcal Tv\|_\Y&\le C\|v\|_{H^2(\mathcal O')}
 \le C_{\mathcal O,\lambda}\|v\|_{L^2(\mathcal O)} .\qedhere
\end{align*}
\end{proof}

\begin{theorem}\label{sm:thm-transfer}
Let $Jf=f|_{\mathcal O}$ and let $D=D^*$ be bounded on $L^2(\R^2;\R)$.
If $\ran(JD)\subset\mathcal Z$, then $D$ has a two-sided trace satisfying
\begin{equation}\label{sm:eq-transfer}
 \|\mathcal TD\mathcal T^*\|_{\Y\to\Y}
 \le C_{\mathcal O,\lambda}^2\|D\|_{L^2\to L^2}.
\end{equation}
If $D$ has a kernel $K$ smooth near $\Gamma\times\Gamma$, then
$\mathcal TD\mathcal T^*$ has kernel
\[
 (\mathcal T_x\mathcal T_yK)(x,y)=
 \begin{pmatrix}
 K(x,y)&\partial_{\nu_y}K(x,y)\\
 \partial_{\nu_x}K(x,y)&\partial_{\nu_x}\partial_{\nu_y}K(x,y)
 \end{pmatrix},\qquad (x,y)\in\gamma\times\gamma .
\]
\end{theorem}

\begin{proof}
Let $P_{\mathcal Z}$ denote the orthogonal projection onto $\mathcal Z$
and put $E=\mathcal TP_{\mathcal Z}J$. Define $\mathcal TD\mathcal T^*=EDE^*$.
Since $P_{\mathcal Z}JD=JD$, \eqref{sm:eq-collar} gives
\[
 ED=\mathcal T JD,\qquad
 \|\mathcal TD\mathcal T^*\|=\|EDE^*\|
 \le\|E\|^2\|D\|\le C_{\mathcal O,\lambda}^2\|D\|.
\]
Let $E_1:L^2(\R^2;\R)\to\Y$ be bounded and let $E_1D=ED$.
Since $D=D^*$,
\[
 DE_1^*=(E_1D)^*=(ED)^*=DE^*,\qquad
 E_1DE_1^*=EDE_1^*=EDE^* .
\]

Choose $\chi\in C_c^\infty(\mathcal O)$ equal to $1$ near $\Gamma$.
Put $\mathcal T_\delta v=\mathcal T(\rho_\delta*(\chi v))$ and
$E_\delta=\mathcal T_\delta P_{\mathcal Z}J$.
Since $|1-\widehat\rho(\delta\xi)|\le\delta|\xi|$,
\[
 (1+|\xi|^2)^2|1-\widehat\rho(\delta\xi)|^2
 \le\delta^2|\xi|^2(1+|\xi|^2)^2\le\delta^2(1+|\xi|^2)^3 .
\]
Let $v\in\mathcal Z$. As $\mathcal Tv=\mathcal T(\chi v)$, the trace
theorem, Plancherel's theorem and \eqref{sm:eq-collar} give
\[
 \|(\mathcal T_\delta-\mathcal T)v\|_\Y
 \le C\|\rho_\delta*(\chi v)-\chi v\|_{H^2}
 \le C\delta\|\chi v\|_{H^3}
 \le C'\delta\|v\|_{L^2(\mathcal O)} .
\]
Hence $\|E_\delta-E\|\le C'\delta\|P_{\mathcal Z}J\|\le C'\delta$.
Since $P_{\mathcal Z}JDJ^*P_{\mathcal Z}=JDJ^*$,
\begin{align*}
 \mathcal T_\delta JDJ^*\mathcal T_\delta^*-EDE^*
 &=E_\delta DE_\delta^*-EDE^*\\
 &=(E_\delta-E)DE_\delta^*+ED(E_\delta-E)^*,\\
 \|\mathcal T_\delta JDJ^*\mathcal T_\delta^*-EDE^*\|
 &\le\|E_\delta-E\|\,\|D\|\,(\|E_\delta\|+\|E\|)
 \le C\delta\|D\|.
\end{align*}
If $K$ is smooth near $\Gamma\times\Gamma$, then
\[
 K_\delta=(\rho_\delta\otimes\rho_\delta)*((\chi\otimes\chi)K)
 \longrightarrow K\quad\text{in }C^2\text{ near }\Gamma\times\Gamma .
\]
Thus the kernels satisfy
\[
 \sup_{x,y\in\gamma}
 \bigl\|\mathcal T_x\mathcal T_y(K_\delta-K)(x,y)\bigr\|
 \longrightarrow0 .\qedhere
\]
\end{proof}

Write $W=W_{h,\varepsilon}$, $R_W=(\Delta^2+W+\lambda)^{-1}$ and
$R_0=R_0(\lambda)$. By the resolvent identity,
\[
 R_W-R_0=-R_0WR_W=-R_0WR_0+R_0WR_WWR_0 .
\]
For $x,y\in\mathcal O$ the kernel of $R_W-R_0$ is
\[
 -\langle G_\lambda^x,WG_\lambda^y\rangle
 +\langle WG_\lambda^x,R_W WG_\lambda^y\rangle .
\]
For fixed $h,\varepsilon$ this kernel is smooth on
$\mathcal O\times\mathcal O$ since $\supp W\cap\mathcal O=\varnothing$.
By \eqref{sm:eq-transfer} and Theorem~\ref{sm:thm-smooth},
\[
 \|\mathcal T(R_W-R_0)\mathcal T^*\|
 \le C_{\mathcal O,\lambda}^2(\|R_W\|+\|R_0\|)
 \le C_{\mathcal O,\lambda}^2(1+\lambda^{-1}).
\]

\begin{corollary}\label{sm:cor-response}
Under the assumptions of Theorem~\ref{sm:thm-smooth}, let
\[
 \widetilde F_{h,\varepsilon}=\mathcal T(R_W-R_0)\mathcal T^*,\qquad
 F_h=\mathcal T\bigl((H_h+\lambda)^{-1}-R_0\bigr)\mathcal T^* .
\]
Then
\begin{equation}\label{sm:eq-response-error}
 \|\widetilde F_{h,\varepsilon}-F_h\|_{\Y\to\Y}
 \le C\mathfrak e(h,\varepsilon).
\end{equation}
In particular, \eqref{eq:resolution-smooth-hypothesis} holds with
\[
 F_m^{\rm sm}(p,h)=P_m\widetilde F_{h,h^q}(p)P_m,\qquad
 E(p,h)=C\mathfrak e(h,h^q)=o(\Lh^{-2}).
\]
\end{corollary}

\begin{proof}
Let $D=R_W-(H_h+\lambda)^{-1}$. Then $D=D^*$ and, for all $f\in L^2(\R^2;\R)$,
\[
 (\Delta^2+\lambda)Df=0\quad\text{in }\mathcal O,\qquad
 \ran(JD)\subset\mathcal Z .
\]
By \eqref{sm:eq-transfer} and \eqref{sm:eq-resolvent-error},
\[
 \|P_m(\widetilde F_{h,\varepsilon}-F_h)P_m\|
 \le\|\widetilde F_{h,\varepsilon}-F_h\|
 =\|\mathcal TD\mathcal T^*\|
 \le C_{\mathcal O,\lambda}^2\|D\|
 \le C\mathfrak e(h,\varepsilon).
\]
Taking $N=2$ in \eqref{sm:eq-superlog} gives
$\mathfrak e(h,h^q)=o(\Lh^{-2})$.
\end{proof}

\section*{Declarations}

\subsection*{Funding}
The Committee of Science of the Ministry of Science and Higher Education
of the Republic of Kazakhstan supported this research under grants
BR31714735 and AP32319153.

\subsection*{Conflict of interest}
The author declares no conflict of interest.

\subsection*{Data availability}
No datasets were generated or analysed in this study.

\subsection*{Code availability}
Not applicable.

\subsection*{Ethics approval}
Not applicable.

\subsection*{Declaration of generative AI use}
The author used ChatGPT and Claude for language editing. ChatGPT also
assisted with literature searches, reference verification, revision of
proofs and symbolic checks of selected calculations. The author takes responsibility for the proofs, citations, and final text.

\end{document}